\pdfoutput=1
\documentclass[aip,jcp,reprint,amsmath,amssymb]{revtex4-2}

\usepackage{graphicx}
\usepackage{dcolumn}
\usepackage{bm}
\usepackage{textcomp}
\usepackage{hyperref}
\usepackage{xcolor}

\begin{document}

\title{Hierarchical Equations of Motion for Single-Qubit Fixed and Randomized Superconducting Circuits under Composite $1/f$ and Random Telegraph Noise}

\author{Yinjia Chen}
\author{Qiang Shi}
\email{qshi@iccas.ac.cn}
\affiliation{Beijing National Laboratory for Molecular Sciences, State Key Laboratory for Structural Chemistry of Unstable and Stable Species, Institute of Chemistry, Chinese Academy of Sciences, Zhongguancun, Beijing 100190, China}
\affiliation{University of Chinese Academy of Sciences, Beijing 100049, China}

\date{\today}

\begin{abstract}
Low-frequency longitudinal fluctuations in superconducting qubits often combine a broadband Gaussian $1/f$ background with strongly coupled discrete two-level fluctuators generating non-Gaussian random telegraph noise (RTN). We develop a deterministic, non-perturbative framework---coupling a classical-bath hierarchical equations of motion (HEOM) description of the $1/f$ background to a configuration-resolved stochastic Liouville equation (SLE) for RTN in matrix product state (MPS) form (HEOM--SLE)---and extend it to a deterministic randomized benchmarking protocol (RB-HEOM) that leverages ensemble-averaged HEOM evolution to compute sequence-averaged Clifford fidelities directly. Comparing composite $1/f+\mathrm{RTN}$ environments against spectrally matched Gaussian Ornstein--Uhlenbeck ($1/f+\mathrm{OU}$) benchmarks reveals that two-point spectral matching and separate-channel approximations fail in a strongly protocol-dependent manner under finite-duration control pulses. In single-axis Carr--Purcell--Meiboom--Gill (CPMG) dynamical decoupling, full-channel Pauli transfer matrix (PTM) diagnostics show that RTN enhances coherent axis-tilt errors whereas matched OU induces stronger residual infidelity, yielding a negative non-Gaussian infidelity shift that is strongly suppressed by alternating XY4 and reverses sign in the diagonal PTM elements $\Delta\mathcal{R}^{\mathrm{NG}}_{XX}$ and $\Delta\mathcal{R}^{\mathrm{NG}}_{ZZ}$ at strong coupling. Conversely, under identical noise parameters, \texttt{PhasedXZ} Clifford RB exhibits a positive non-Gaussian infidelity shift: RB-HEOM closely matches the analytical Gaussian determinant benchmark of Brillant \textit{et al.} [Phys. Rev. Lett. \textbf{135}, 070601 (2025)] for $1/f+\mathrm{OU}$ while revealing clear non-Gaussian deviations for $1/f+\mathrm{RTN}$. Resetting the auxiliary density operators at each layer boundary suppresses this non-Gaussian contrast and removes non-exponential decay curvature, directly demonstrating that cross-gate bath memory governs non-Gaussian error accumulation in randomized circuits.
\end{abstract}

\maketitle

% ==============================================================================
% SECTION I: INTRODUCTION
% ==============================================================================
\section{Introduction}
\label{sec:introduction}

Low-frequency fluctuations with a characteristic $1/f^\alpha$ ($\alpha \approx 1$) power spectral density (PSD) over many decades are a pervasive source of dephasing, parameter drift, and control errors in superconducting quantum processors~\cite{Paladino19,ithier05,krantz19,kjaergaard20,bylander11,quintana17,rower23}, commonly attributed to ensembles of microscopic two-level fluctuators (TLFs) with broadly distributed switching rates~\cite{Paladino19,dutta81}. When many weakly coupled TLFs contribute comparably, the central limit theorem justifies a Gaussian noise description completely specified by the two-point correlation function. In modern high-coherence devices with sparse defect densities or heavy-tailed coupling distributions, however, one or a few strongly coupled TLFs can dominate the dynamics, introducing distinctly non-Gaussian random telegraph noise (RTN) signatures such as Ramsey beating, stepwise dynamical-decoupling (DD) decay, and non-vanishing higher-order cumulants~\cite{schriefl06,galperin06a,mehmandoost24,mcCourt23,wu25,norris16,sung19,ramon19,wudarski23}.

Physically, these low-frequency two-level fluctuators (TLFs) have energy splittings $\Delta E \lesssim k_B T$, so thermally activated switching generates classical longitudinal ($Z$-type) RTN that modulates the qubit transition frequency and drives pure dephasing~\cite{Paladino19,muller19}. They are distinct from near-resonant quantum two-level systems (TLSs) with $\Delta E \sim \hbar\omega_q \gg k_B T$, which couple transversely ($X$-type) to induce avoided crossings and $T_1$ energy-relaxation fluctuations---often themselves spectrally shifted by nearby thermally active TLFs~\cite{muller19,klimov18}. In this work we focus on longitudinal $Z$-type dephasing under composite $1/f+\mathrm{RTN}$ noise. While the idle pure-dephasing coherence factor factorizes cleanly into a product of Gaussian and RTN envelopes for independent longitudinal sources~\cite{bergli09}, finite-duration microwave control pulses do not commute with the longitudinal noise operator, intertwining the Gaussian bath memory kernel, discrete telegraph switching, and the control trajectory within a single time-ordered evolution~\cite{cywinski08,chen26}.

Beyond fixed dynamical-decoupling sequences, randomized circuit protocols---including randomized benchmarking (RB)~\cite{knill00,figueroa22}, cross-entropy benchmarking (XEB) in random circuit sampling~\cite{arute19,morvan24}, and Pauli twirling via randomized compiling (RC)~\cite{wallman16,hashim21,winick22}---play a central role in characterizing and tailoring coherent errors on superconducting processors. Under Markovian noise, gate randomization converts systematic coherent errors into stochastic Pauli or depolarizing channels, yet temporally correlated noise and finite-duration control pulses break this simple picture~\cite{groszkowski23,gulacsi25,brillant25}. Recent analytical frameworks have addressed non-Markovian RB via process-tensor quality maps~\cite{figueroa22} and Fredholm-determinant resummations for time-correlated Gaussian noise under finite-duration gates~\cite{brillant25}, but non-perturbative, deterministic simulation of composite \emph{non-Gaussian} ($1/f+\mathrm{RTN}$) environments in finite-pulse randomized circuits has remained an open challenge.

In this work, we address both the methodological and physical challenges within a unified deterministic framework. We construct a coupled HEOM--SLE master equation in an extended density-operator space represented as a matrix product state (MPS), where the classical Gaussian $1/f$ noise is treated within the hierarchical equations of motion (HEOM) framework~\cite{tanimura06,shi09c,shi18,sarovar12,chen26} while the discrete RTN is governed by a classical master equation (SLE)~\cite{shapiro78,saira07a,chen11b} under arbitrary time-dependent drives. Leveraging the ensemble-averaged evolution of HEOM, we further construct a deterministic RB dynamical protocol---denoted RB-HEOM---that is exact for linear extended-space propagation and directly yields the sequence-averaged survival fidelity of 24-gate \texttt{PhasedXZ} Clifford circuits at arbitrary depth. By comparing composite $1/f+\mathrm{RTN}$ environments against spectrally matched $1/f+\mathrm{OU}$ controls (sharing the exact two-point correlation function at all times), we uncover a striking protocol-dependent contrast: at identical noise parameters, fixed $Y$-CPMG and randomized \texttt{PhasedXZ} RB exhibit opposite-sign non-Gaussian infidelity shifts, governed by coherent--incoherent error partitioning, finite-pulse non-commutativity, and cross-gate environmental memory.

The remainder of this paper is organized as follows. Section~\ref{sec:methods} introduces the composite noise model, the HEOM--SLE MPS formulation, the full-channel Pauli transfer matrix (PTM) diagnostics, and the deterministic RB-HEOM recursion. Section~\ref{sec:fixed_dd} analyzes fixed DD sequences (X/Y-CPMG and XY4), mapping the Bloch geometry, operational coherent--incoherent channel decomposition, PTM parameter dependence across $(\Delta\tau_p, \nu/\Delta)$, and the breakdown of separate $1/f$ and RTN evolution. Section~\ref{sec:rb} presents microsecond-scale \texttt{PhasedXZ} RB results, benchmarking against the Gaussian determinant theory of Ref.~\cite{brillant25}, isolating cross-gate memory via per-layer environment resets, and synthesizing the fixed-versus-randomized contrast. Section~\ref{sec:conclusion} discusses implications for superconducting-qubit noise characterization and concludes.

% ==============================================================================
% SECTION II: THEORY AND METHODS
% ==============================================================================
\section{Theory and Methods}
\label{sec:methods}

\subsection{Composite $1/f$ and random telegraph noise model}
\label{subsec:noise_model}

We consider a driven superconducting qubit coupled longitudinally to two statistically independent low-frequency noise components: a broadband classical Gaussian $1/f$ background $\xi_G(t)$ and an explicit discrete Markovian telegraph fluctuator $\xi_R(t)$. In the rotating frame of the qubit transition frequency (with $\hbar = 1$), the stochastic Hamiltonian is
\begin{equation}
\begin{aligned}
H_{\mathrm{tot}}(t) &= H_S(t) + H_{\mathrm{noise}}(t), \\
H_{\mathrm{noise}}(t) &= \bigl[\xi_G(t) + \xi_R(t)\bigr]\sigma_z,
\end{aligned}
\label{eq:H_tot}
\end{equation}
where $H_S(t)$ is the time-dependent microwave control Hamiltonian and $\sigma_z$ is the Pauli-$Z$ matrix. Throughout this work, times are expressed in nanoseconds, noise amplitudes in $\mathrm{rad/ns}$, and switching rates in $\mu\mathrm{s}^{-1}$ (without extra factors of $2\pi$).

Physically, a $1/f$ spectrum arises from an ensemble of weakly coupled two-level fluctuators whose switching or tunneling parameters are distributed log-uniformly across decades of relaxation rates~\cite{dutta81,Paladino19,muller19}. Motivated by this microscopic picture, we represent the stationary zero-mean classical Gaussian $1/f$ background as a superposition of $M$ independent classical Ornstein--Uhlenbeck (OU) processes with positive weights,
\begin{equation}
\begin{aligned}
\xi_G(t) &= \sum_{k=1}^{M} \eta_k(t), \\
C_G(t) &= \langle \xi_G(t)\xi_G(0)\rangle = \sum_{k=1}^{M} g_k e^{-\gamma_k |t|},
\end{aligned}
\label{eq:C_G}
\end{equation}
where $g_k > 0$ and $\gamma_k > 0$ are the variance and relaxation rate of the $k$-th real-exponential mode, yielding the two-sided PSD of the Hamiltonian noise coefficient $\xi_G(t)$,
\begin{equation}
S_G(\omega) = \int_{-\infty}^{\infty} dt\, C_G(t) e^{-i\omega t}
= \sum_{k=1}^{M} \frac{2 g_k \gamma_k}{\omega^2 + \gamma_k^2}.
\label{eq:S_G}
\end{equation}
Using a non-negative least-squares spectral fit against a continuous soft-cutoff $1/f$ target over the $1\,\mathrm{kHz}$--$100\,\mathrm{MHz}$ band, we obtain an $M = 17$ mode parameterization with integrated background amplitude $\sigma_G = \sqrt{\sum_{k=1}^{M} g_k} \approx 1.746 \times 10^{-3}\,\mathrm{rad/ns}$ (analytical pure-dephasing Ramsey time $T_\phi \approx 534\,\mathrm{ns}$). All fixed and randomized circuit calculations share this identical 17-mode Gaussian background.

The discrete RTN component $\xi_R(t) = a_{s(t)}$ is a symmetric two-state Markov process $s(t) \in \{0,1\}$ switching between
\begin{equation}
a_0 = -\Delta, \qquad a_1 = +\Delta,
\label{eq:rtn_levels}
\end{equation}
with equal transition rates $\nu_{01} = \nu_{10} = \nu$ and stationary probabilities $P_0^{\mathrm{ss}} = P_1^{\mathrm{ss}} = 1/2$~\cite{zwanzig01}. Under the longitudinal coupling $\xi_R(t)\sigma_z$, the two configurations shift the qubit transition angular frequency by $\pm 2\Delta$ (ordinary frequency half-splitting $\Delta/\pi$). The autocorrelation function and two-sided Lorentzian PSD of the Hamiltonian coefficient $\xi_R(t)$ are
\begin{equation}
\begin{aligned}
C_R(t) &= \langle \xi_R(t)\xi_R(0)\rangle = \Delta^2 e^{-2\nu |t|}, \\
S_R(\omega) &= \frac{4\Delta^2\nu}{\omega^2 + (2\nu)^2},
\end{aligned}
\label{eq:C_R_S_R}
\end{equation}
with the distributional static limit $S_R(\omega) \to 2\pi\Delta^2\delta(\omega)$ as $\nu \to 0$.

To isolate genuinely non-Gaussian higher-order statistical effects from changes in the two-point spectrum, we construct a spectrally matched Gaussian benchmark ($1/f+\mathrm{matched\ OU}$) by replacing $\xi_R(t)$ with a single additional classical Gaussian OU mode $\eta_{\mathrm{OU}}(t)$ parameterized by
\begin{equation}
g_{\mathrm{OU}} = \Delta^2, \qquad \gamma_{\mathrm{OU}} = 2\nu.
\label{eq:matched_ou}
\end{equation}
By construction, $1/f+\mathrm{RTN}$ and $1/f+\mathrm{matched\ OU}$ share the exact same first- and second-order correlation functions at all times and frequencies, differing strictly in fourth- and higher-order cumulants~\cite{bergli09}. In the static limit $\nu \to 0$, symmetric RTN reduces to frozen binary disorder ($\xi_R = \pm\Delta$, fixed $\xi_R^2 = \Delta^2$), whereas the matched OU process reduces to frozen Gaussian disorder ($\xi_{\mathrm{OU}} \sim \mathcal{N}(0,\Delta^2)$, fluctuating $\xi_{\mathrm{OU}}^2$).

We organize the physical regimes in terms of the dimensionless control and noise parameters $\Delta\tau_p$, $\nu/\Delta$, and $d/\tau_p$, summarized in Table~\ref{tab:params}. Unless stated otherwise, our reference parameter point uses square microwave pulses of duration $\tau_p = 15\,\mathrm{ns}$, background strength $\sigma_G\tau_p \approx 0.0262$, dimensionless RTN coupling $\Delta^*\tau_p = 0.030$ ($\Delta^* = 0.002\,\mathrm{rad/ns}$, corresponding to a free-evolution relative phase magnitude $2\Delta^*\tau_p = 0.060\,\mathrm{rad}$ over $\tau_p$), and switching rate $\nu^* = 0.1\,\mu\mathrm{s}^{-1}$ ($\nu^*/\Delta^* = 0.05$). Fixed DD sequences use center-to-center interpulse spacing $d = 100\,\mathrm{ns}$ ($d/\tau_p \approx 6.67$) up to $N = 40$ pulses ($T_{40} = 4.0\,\mu\mathrm{s}$), whereas RB sequences employ back-to-back single-qubit Clifford slots of duration $\tau_g = \tau_p = 15\,\mathrm{ns}$ up to $m = 160$ layers ($2.4\,\mu\mathrm{s}$).

\begin{table*}[t]
\caption{Summary of physical and dimensionless model parameters used in the fixed dynamical decoupling (DD) and randomized benchmarking (RB) simulations.}
\label{tab:params}
\begin{ruledtabular}
\begin{tabular}{lcc}
Parameter & Symbol & Value / Range \\
\hline
Square $\pi$-pulse / RB slot duration & $\tau_p$ ($\tau_g$) & $15\,\mathrm{ns}$ \\
DD center-to-center pulse spacing & $d$ ($d/\tau_p$) & $100\,\mathrm{ns}$ ($6.67$) \\
$1/f$ soft-cutoff frequency band & $[\omega_{\mathrm{lc}}, \omega_{\mathrm{hc}}]/(2\pi)$ & $1\,\mathrm{kHz}$--$100\,\mathrm{MHz}$ \\
17-mode $1/f$ rms amplitude & $\sigma_G\tau_p$ ($\sigma_G$) & $0.0262$ ($1.746\times 10^{-3}\,\mathrm{rad/ns}$) \\
Dimensionless RTN coupling & $\Delta^*\tau_p$ ($\Delta^*$) & $0.030$ ($0.002\,\mathrm{rad/ns}$) \\
Reference switching-rate ratio & $\nu^*/\Delta^*$ ($\nu^*$) & $0.05$ ($0.1\,\mu\mathrm{s}^{-1}$) \\
RTN amplitude scan ($Y$-CPMG) & $\Delta\tau_p$ & $0, 0.0075, 0.015, 0.030, 0.060$ \\
RTN rate scan ($Y$-CPMG) & $\nu/\Delta^*$ & $0, 5\times 10^{-3}, 0.05, 0.5, 5, 50$ \\
DD / RB maximum depth & $N_{\max}$ / $m_{\max}$ & $40$ ($4.0\,\mu\mathrm{s}$) / $160$ ($2.4\,\mu\mathrm{s}$) \\
\end{tabular}
\end{ruledtabular}
\end{table*}

\subsection{HEOM--SLE formulation and matrix product state propagation}
\label{subsec:heom_sle_mps}

\subsubsection{Control Hamiltonian and gate implementation}
\label{subsubsec:control_hamiltonian}

Both fixed dynamical-decoupling sequences and arbitrary single-qubit Clifford gates are generated by the unified rotating-frame microwave control Hamiltonian
\begin{equation}
H_S(t) = \frac{\Omega(t)}{2}\bigl[\cos\phi(t)\,\sigma_x + \sin\phi(t)\,\sigma_y\bigr],
\label{eq:H_ctrl}
\end{equation}
where $\Omega(t)$ is the drive envelope and $\phi(t)$ is the microwave phase. For fixed DD sequences ($X$-CPMG, $Y$-CPMG, and alternating XY4), each slot of duration $d$ applies a square $\pi$ pulse ($\Omega = \pi/\tau_p$ over duration $\tau_p$, with $\phi = 0$ for $X$ and $\phi = \pi/2$ for $Y$) centered between two free-evolution intervals of length $(d - \tau_p)/2$. More generally, arbitrary single-qubit Clifford gates are compiled in the native \texttt{PhasedXZ} parameterization widely used on superconducting hardware,
\begin{equation}
U(x, a, z) = R_z\bigl(\pi(z + a)\bigr)\, R_x(\pi x)\, R_z(-\pi a),
\label{eq:phasedxz}
\end{equation}
where $R_\alpha(\theta) = \exp(-i\theta\sigma_\alpha/2)$, $x \in \{0, \frac{1}{2}, 1\}$ selects the physical microwave rotation angle ($\mathrm{idle}$, $\pi/2$, or $\pi$) implemented via Eq.~\eqref{eq:H_ctrl} with a square pulse of duration $\tau_p$ and amplitude $\Omega = \pi x / \tau_p$ ($\phi = 0$), and the $Z$-rotations are zero-duration, error-free Virtual-$Z$ frame updates. With the quarter-turn phase set $A = \{0, \frac{1}{2}, 1, \frac{3}{2}\}$, our 24-element single-qubit Clifford compiler $\mathcal{C}_1$ assigns $z \in A$ and $a = 0$ for the 4 idle ($x=0$) and 4 $\pi$ ($x=1$) gates, and $(a, z) \in A \times A$ for the 16 $\pi/2$ ($x=\frac{1}{2}$) gates; fixed $X$- and $Y$-CPMG $\pi$ pulses arise as special cases $(x,a,z)=(1,0,0)$ and $(1,\frac{1}{2},0)$ (up to global phase). Because Virtual-$Z$ rotations commute strictly with longitudinal $\sigma_z$ noise, the noisy superoperator $\mathcal{P}_g$ of any compiled gate $g = (x, a, z) \in \mathcal{C}_1$ factors as
\begin{equation}
\mathcal{P}_g = \mathcal{Z}_{\pi(z+a)} \circ \mathcal{P}_x \circ \mathcal{Z}_{-\pi a},
\label{eq:virtual_z_sym}
\end{equation}
where $\mathcal{Z}_\phi(\cdot) = R_z(\phi)(\cdot)R_z^\dagger(\phi)$ and $\mathcal{P}_x$ denotes the physical slot propagator for rotation $R_x(\pi x)$. Thus all 24 single-qubit Clifford gates are generated from only three distinct physical slot propagators ($\mathrm{idle}$, $X_\pi$, and $X_{\pi/2}$) dressed by exact pre- and post-slot Virtual-$Z$ rotations.

\subsubsection{HEOM--SLE and MPS propagation}
\label{subsubsec:heom_mps}

We expand the prescribed classical OU background [Eq.~\eqref{eq:C_G}] in Hermite modes to obtain hierarchical equations of motion (HEOM)~\cite{tanimura06,shi09c,shi18,sarovar12}, and resolve each auxiliary density operator (ADO) by the two telegraph configurations through a stochastic Liouville equation (SLE)~\cite{shapiro78,chen11b,saira07a}. Because $C_G(t)$ is real by construction for the classical noise model, each OU mode requires a single real hierarchy index $n_k$ (truncated at local depth $n_b$) with commutator couplings between adjacent tiers. We refer to the resulting coupled hierarchy as HEOM--SLE:
\begin{align}
\frac{d}{dt}\rho_{\mathbf{n}, s}(t)
=& -i\bigl[H_S(t) + a_s\sigma_z,\, \rho_{\mathbf{n}, s}(t)\bigr]
\nonumber\\
 & - \left(\sum_{k=1}^{M} n_k \gamma_k\right)\rho_{\mathbf{n}, s}(t)
   + \sum_{s'=0,1} W_{ss'}\,\rho_{\mathbf{n}, s'}(t)
\nonumber\\
 & -i\sum_{k=1}^{M} \sqrt{(n_k + 1)g_k}\,\bigl[\sigma_z,\, \rho_{\mathbf{n}_k^+, s}(t)\bigr]
\nonumber\\
 & -i\sum_{k=1}^{M} \sqrt{n_k g_k}\,\bigl[\sigma_z,\, \rho_{\mathbf{n}_k^-, s}(t)\bigr].
\label{eq:heom_sle}
\end{align}
Here $\mathbf{n} = (n_1, \dots, n_M)$, $\mathbf{n}_k^{\pm}$ increments or decrements $n_k$ by unity, and the symmetric Markov transition matrix has entries $W_{00} = W_{11} = -\nu$ and $W_{01} = W_{10} = +\nu$. For the spectrally matched $1/f+\mathrm{OU}$ benchmark, the terminal RTN index is omitted and one additional OU mode ($g_{M+1} = \Delta^2$, $\gamma_{M+1} = 2\nu$) is appended to $\mathbf{n}$. Assuming a factorized initial state with stationary RTN occupations, we initialize $\rho_{\mathbf{0}, s}(0) = P_s^{\mathrm{ss}}\rho_S(0)$ and $\rho_{\mathbf{n}\neq\mathbf{0}, s}(0) = 0$. The physical reduced density operator (RDO) is obtained at any time $t$ by summing the root ADO over the RTN configurations,
\begin{equation}
\rho(t) = \sum_{s=0,1} \rho_{\mathbf{0}, s}(t).
\label{eq:rdo_readout}
\end{equation}
Because the drive $H_S(t)$, the Gaussian memory hierarchy, and the conditional RTN shift $a_s\sigma_z$ enter a single time-ordered generator, Eq.~\eqref{eq:heom_sle} treats the non-commutative interplay between finite pulses and both noise components non-perturbatively without trajectory sampling.

\begin{figure*}[t]
\centering
\includegraphics[width=\textwidth]{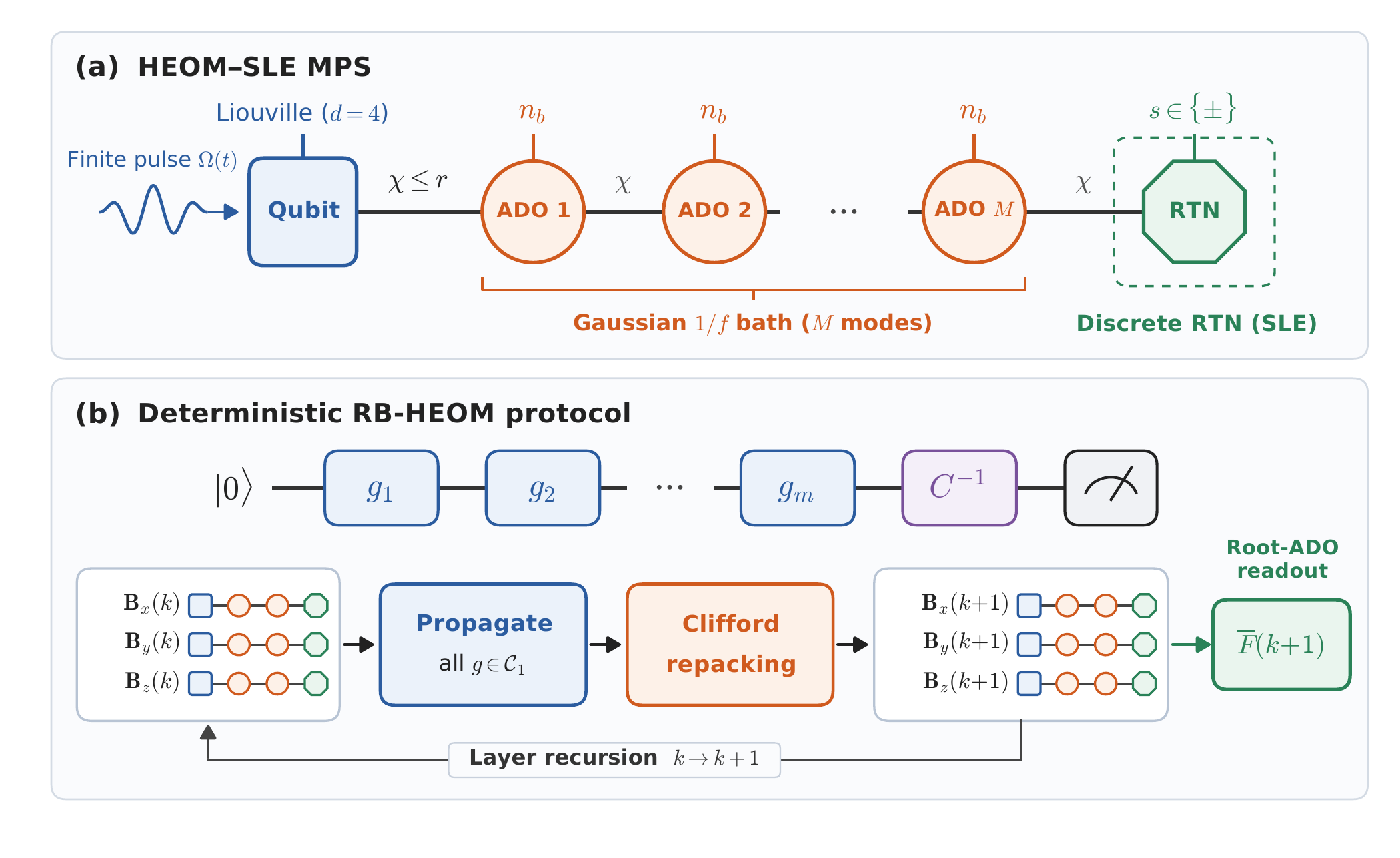}
\caption{Schematic of the deterministic HEOM--SLE and RB-HEOM simulation frameworks. (a) HEOM--SLE MPS: the driven qubit Liouville site ($d=4$, subject to finite pulse $\Omega(t)$) is coupled via virtual MPS bonds ($\chi \le r$) to $M$ classical Gaussian $1/f$ OU auxiliary density operator (ADO) sites (local dimension $n_b$) and a terminal two-state RTN site ($s \in \{\pm\}$). (b) Deterministic RB-HEOM protocol: to evaluate sequence-averaged fidelities over random single-qubit Clifford sequences $g_k \in \mathcal{C}_1$, the Bloch-weighted MPS objects $\mathbf{B}_{x,y,z}(k)$ are propagated across all $g \in \mathcal{C}_1$, linearly repacked by the ideal Clifford Bloch rotation matrices $O_{ij}(g)$ to form $\mathbf{B}_{x,y,z}(k+1)$, and read out at the root ADO to obtain the ideal-recovery survival fidelity $\bar{F}(k+1)$.}
\label{fig:methods_schematic}
\end{figure*}

To overcome the exponential growth ($n_b^M$) of the ADO space, we represent the extended state tensor $\rho_{\mathbf{n}, s}^{ij}$ as a matrix product state (MPS)~\cite{shi18,guan24},
\begin{equation}
\begin{aligned}
\rho_{\mathbf{n}, s}^{ij}
\approx \sum_{\{\alpha\}}
& A_0^{i, \alpha_0}
A_1^{n_1, \alpha_0 \alpha_1}
\cdots
A_M^{n_M, \alpha_{M-1}\alpha_M} \\
& \times A_{M+1}^{j, \alpha_M \alpha_{M+1}}
C_{M+2}^{s, \alpha_{M+1}},
\end{aligned}
\label{eq:mps_ansatz}
\end{equation}
where $i, j \in \{0,1\}$ are the qubit bra and ket indices (equivalently grouped into a $d=4$ Liouville-space qubit site in Fig.~\ref{fig:methods_schematic}(a)), $A_1, \dots, A_M$ carry the $M$ Gaussian OU hierarchy indices (local dimension $n_b$), $C_{M+2}$ is the terminal RTN site (local dimension $2$), and virtual bond dimensions are capped at $\chi \le r$. Appending the two-dimensional RTN site $C_{M+2}$ incurs minimal computational overhead relative to pure-$1/f$ HEOM--MPS simulations~\cite{chen26}.

During finite-duration control pulses ($H_S(t) \neq 0$), we propagate the MPS using the projector-splitting time-dependent variational principle (KSL/TDVP) integrator~\cite{lubich15,shi18} with step size $\delta t = 0.1875\,\mathrm{ns}$. During noise-only idle intervals ($H_S(t) = 0$), $\sigma_z$ is diagonal in the computational basis, so Eq.~\eqref{eq:heom_sle} decouples into single-site generators; we therefore accelerate idle propagation using exact block-exponential propagation. Ideal instantaneous-pulse benchmarks retain the identical slot duration with the ideal unitary applied instantaneously at the slot midpoint while the continuous noise evolves uninterrupted across the two half-slots.

\subsection{Pauli transfer matrix diagnostics}
\label{subsec:ptm_diagnostics}

Single-state coherence metrics such as $D_N = |\rho_{01}^{\mathrm{id}}| - |\rho_{01}^{\mathrm{fin}}|$ depend sensitively on the alignment of the initial state with the effective error rotation axis. To obtain a complete, state-independent characterization of fixed DD channels ($X$-CPMG, $Y$-CPMG, XY4, and XY8) at stroboscopic times $T_N = Nd$, we evolve four tomographically complete initial states $\{|0\rangle, |1\rangle, |+\rangle, |+i\rangle\}$ through HEOM--SLE and reconstruct the $4\times 4$ error Pauli transfer matrix (PTM) in the ideal toggling frame,
\begin{equation}
\mathcal{R}_{ij}(T_N) = \frac{1}{2}\mathrm{Tr}\!\left[P_i\,\mathcal{U}_{\mathrm{id}}^\dagger(T_N)\,\mathcal{E}(T_N)[P_j]\,\mathcal{U}_{\mathrm{id}}(T_N)\right],
\label{eq:ptm_error}
\end{equation}
with $P_i, P_j \in \{I, \sigma_x, \sigma_y, \sigma_z\}$ and ideal circuit unitary $\mathcal{U}_{\mathrm{id}}$. From $\mathcal{R}(T_N)$ we also construct the trace-normalized Choi matrix $\Lambda_{\mathrm{err}} = \frac{1}{2}\sum_{a,b=0,1}|a\rangle\langle b|\otimes \mathcal{E}_{\mathrm{err}}(|a\rangle\langle b|)$ to audit complete positivity and trace preservation, and evaluate the average channel fidelity and infidelity~\cite{horodecki99,nielsen02avg},
\begin{equation}
F_{\mathrm{avg}}(N) = \frac{\mathrm{Tr}\!\left[\mathcal{R}(T_N)\right] + 2}{6},
\quad
\epsilon(N) = 1 - F_{\mathrm{avg}}(N).
\label{eq:F_avg_ptm}
\end{equation}

To separate systematic unitary errors from residual channel infidelity, we perform an operational partitioning via optimal single-qubit unitary correction. Defining the maximum channel fidelity achievable under a single ideal post-sequence unitary $V \in \mathrm{SU}(2)$,
\begin{equation}
F_{\mathrm{avg}}^{\mathrm{opt}}(N) = \max_{V \in \mathrm{SU}(2)} F_{\mathrm{avg}}\!\left(\mathcal{V}^\dagger \circ \mathcal{E}_{\mathrm{err}}(T_N)\right),
\label{eq:F_opt}
\end{equation}
we operationally partition the total infidelity into the coherent infidelity removable by a single post-sequence unitary, $\epsilon_{\mathrm{coh}}(N) = F_{\mathrm{avg}}^{\mathrm{opt}}(N) - F_{\mathrm{avg}}(N)$, and the residual incoherent infidelity, $\epsilon_{\mathrm{incoh}}(N) = 1 - F_{\mathrm{avg}}^{\mathrm{opt}}(N)$.

We isolate physical mechanisms through controlled pairwise contrasts evaluated under the full joint dynamics: (i) finite-pulse versus ideal-pulse evolution ($\Delta\mathcal{R}_{ij} = \mathcal{R}^{\mathrm{fin}}_{ij} - \mathcal{R}^{\mathrm{id}}_{ij}$); (ii) $1/f+\mathrm{RTN}$ versus spectrally matched $1/f+\mathrm{OU}$ ($\Delta\epsilon_{\mathrm{NG}} = \epsilon_{1/f+\mathrm{RTN}} - \epsilon_{1/f+\mathrm{OU}}$ and $\Delta\mathcal{R}^{\mathrm{NG}}_{ij} = \mathcal{R}_{1/f+\mathrm{RTN},ij} - \mathcal{R}_{1/f+\mathrm{OU},ij}$) to isolate higher-order non-Gaussian statistics; and (iii) continuous evolution versus per-layer environment memory reset. Explicit additive and multiplicative separability tests comparing joint propagation against isolated $1/f$ and RTN channels are reported directly in Secs.~\ref{subsec:ptm_mapping} and \ref{subsec:rb_memory}.

\subsection{Deterministic RB-HEOM protocol}
\label{subsec:rb_heom}

Leveraging the ensemble-averaged evolution of HEOM--SLE, we construct a deterministic randomized benchmarking protocol---denoted RB-HEOM [Fig.~\ref{fig:methods_schematic}(b)]---that computes the sequence-averaged layer fidelity directly in the extended hierarchy space. Beyond avoiding stochastic convergence noise over random circuits and noise realizations, a key physical advantage of RB-HEOM over Monte Carlo trajectory sampling is that resetting the ADOs at each layer boundary directly isolates the bath-memory contribution to the average gate fidelity.

Let $\boldsymbol{\rho}_C(t_k) = \{\rho_{\mathbf{n}, s; C}(t_k)\}$ denote the full HEOM--SLE extended state after $k$ gate slots along a random Clifford sequence $C = (g_1, \dots, g_k)$, where each slot uniformly draws any single-qubit Clifford gate $g \in \mathcal{C}_1$ with probability $p_g = 1/24$ and evolves under the linear HEOM--SLE superoperator $\mathcal{P}_{g, k+1}$. Because the ideal target state $\rho_C^{\mathrm{id}}(k)$ and the noisy state $\boldsymbol{\rho}_C(t_k)$ are correlated across circuits, $\mathbb{E}_C[\mathrm{Tr}(\rho_C^{\mathrm{id}}\rho_C)] \neq \mathrm{Tr}[\mathbb{E}_C(\rho_C^{\mathrm{id}})\mathbb{E}_C(\rho_C)]$. Expanding the ideal state in the Pauli basis as $\rho_C^{\mathrm{id}}(k) = \frac{1}{2}\bigl(I + \sum_{j=x,y,z} a_{C,j}(k)\sigma_j\bigr)$, the ensemble average closes exactly onto three Bloch-weighted extended MPS objects,
\begin{equation}
\mathbf{B}_j(k) = \mathbb{E}_C\!\left[a_{C,j}(k)\,\boldsymbol{\rho}_C(t_k)\right],
\qquad j \in \{x, y, z\}.
\label{eq:B_def}
\end{equation}
One random Clifford layer updates these three MPS objects by propagating each through all $g \in \mathcal{C}_1$ and linearly repacking with the ideal $3\times 3$ Bloch rotation matrix $O_{ij}(g) = \frac{1}{2}\mathrm{Tr}[\sigma_i U_g \sigma_j U_g^\dagger]$:
\begin{equation}
\mathbf{B}_i(k+1) = \sum_{g \in \mathcal{C}_1} p_g \sum_{j=x,y,z} O_{ij}(g)\,\mathcal{P}_{g, k+1}\mathbf{B}_j(k).
\label{eq:rb_heom_recursion}
\end{equation}
Equation~\eqref{eq:rb_heom_recursion} holds identically for any single-qubit unitary gate ensemble, without requiring a Clifford group. Initializing the root ADOs to $\mathbf{B}_{j;\mathbf{0}, s}(0) = \frac{1}{6}P_s^{\mathrm{ss}}\sigma_j$ directly computes the ensemble-averaged survival fidelity over uniformly distributed pure initial states in a single run, read out from the root ADOs at every layer $k$:
\begin{equation}
\bar{F}(k) = \frac{1}{2}\!\left[1 + \sum_{j=x,y,z} \mathrm{Tr}\!\left(\sigma_j \sum_{s=0,1} B_{j;\mathbf{0}, s}(k)\right)\right].
\label{eq:rb_fidelity_readout}
\end{equation}
This readout corresponds to ideal recovery measurement, isolating intrinsic per-layer error accumulation and cross-gate memory.

To isolate cross-gate environmental memory directly within the same protocol, we introduce a per-layer ADO memory reset superoperator $\mathcal{Q}$ applied to each $\mathbf{B}_j(k)$ immediately after every gate slot:
\begin{equation}
\begin{aligned}
(\mathcal{Q}\mathbf{B}_j)_{\mathbf{0}, s} &= P_s^{\mathrm{ss}} \sum_{s'=0,1} B_{j;\mathbf{0}, s'}, \\
(\mathcal{Q}\mathbf{B}_j)_{\mathbf{n}\neq\mathbf{0}, s} &= 0.
\end{aligned}
\label{eq:ado_reset}
\end{equation}
The map $\mathcal{Q}$ leaves the physical qubit reduced state intact while independently refreshing both classical noise sources between consecutive slots---erasing all Gaussian bath ADOs and re-preparing the RTN configuration in its stationary distribution---thereby removing all cross-slot environmental correlations.

Our deterministic RB-HEOM framework connects directly to two recent non-Markovian RB theories. First, for purely classical Gaussian longitudinal noise with covariance $C(t - t') = \langle \xi(t)\xi(t')\rangle$, Brillant \textit{et al.}~\cite{brillant25} derived an analytical Fredholm-determinant expression for the sequence-averaged RB survival fidelity [Eq.~(16) of Ref.~\cite{brillant25}] within the second-order sequence-cumulant approximation. In our pre-coarse-graining sub-slot discretization using dimensionless Gauss--Legendre nodes and weights $\{s_a, w_a\}$ on each gate slot of duration $\tau_g$, this determinant takes the form
\begin{equation}
\bar{F}_{\mathrm{Gauss}}(m) = \frac{1}{2} + \frac{1}{2}\det\!\left(\mathbf{I} + \frac{8}{3}\tau_g^2\,\boldsymbol{\Sigma}\mathbf{F}\right)^{-1/2},
\label{eq:brillant_det}
\end{equation}
where $\Sigma_{ab} = C(t_a - t_b)$ is the pointwise noise covariance on the sub-slot grid and $F_{ab} = w_a w_b K_{ab}$ is the block-tridiagonal gate-geometry kernel constructed from the toggling-frame noise vectors $\mathbf{n}_g(s)$ ($s \in [0,1]$). After integrating $\mathbf{n}_g(s)$ over each slot for our 24-gate \texttt{PhasedXZ} compiler, the coarse-grained tridiagonal kernel entries are
\begin{equation}
\begin{aligned}
F_{ii} &= F_{\mathrm{curr}} = \frac{1}{6} + \frac{6}{\pi^2}, \\
F_{i,i+1} &= F_{i+1,i} = \frac{F_{\mathrm{prev}}^{\mathrm{PRL}}}{2} = \left(\frac{1}{6} + \frac{4}{3\pi}\right)^2,
\end{aligned}
\label{eq:phasedxz_F_constants}
\end{equation}
where $F_{\mathrm{prev}}^{\mathrm{PRL}} = 2\bigl(\frac{1}{6} + \frac{4}{3\pi}\bigr)^2 \approx 0.6988$ is the adjacent-gate overlap constant in the full Pauli-trace convention of Ref.~\cite{brillant25}. Evaluating Eq.~\eqref{eq:brillant_det} with a converged 12-node-per-slot quadrature provides an independent analytical benchmark for RB-HEOM in the Gaussian limits ($1/f$ and $1/f+\mathrm{matched\ OU}$), while RB-HEOM extends non-perturbatively to non-Gaussian $1/f+\mathrm{RTN}$ environments. Second, for independent gate draws, Eq.~\eqref{eq:rb_heom_recursion} gives the Haar-input, ideal-recovery sequence fidelity (as distinct from a protocol appending a noisy final inverse gate~\cite{figueroa22}). In the instantaneous midpoint protocol, regrouping adjacent half-idles yields common inter-kick noise maps $D^2$, with endpoint half-idles absorbed into state preparation and readout, recovering the gate-independent quality-map limit of Ref.~\cite{figueroa22}; per-layer reset $\mathcal{Q}$ recovers the Markovianized limit, whereas finite-pulse \texttt{PhasedXZ} RB-HEOM solves the gate-dependent non-Markovian RB problem non-perturbatively.

% ==============================================================================
% SECTION III: FIXED DYNAMICAL DECOUPLING
% ==============================================================================
\section{Fixed Dynamical Decoupling}
\label{sec:fixed_dd}

\subsection{Coherence geometry and channel decomposition}
\label{subsec:dd_geometry_channel}

\begin{figure*}[t]
\centering
\includegraphics[width=\textwidth]{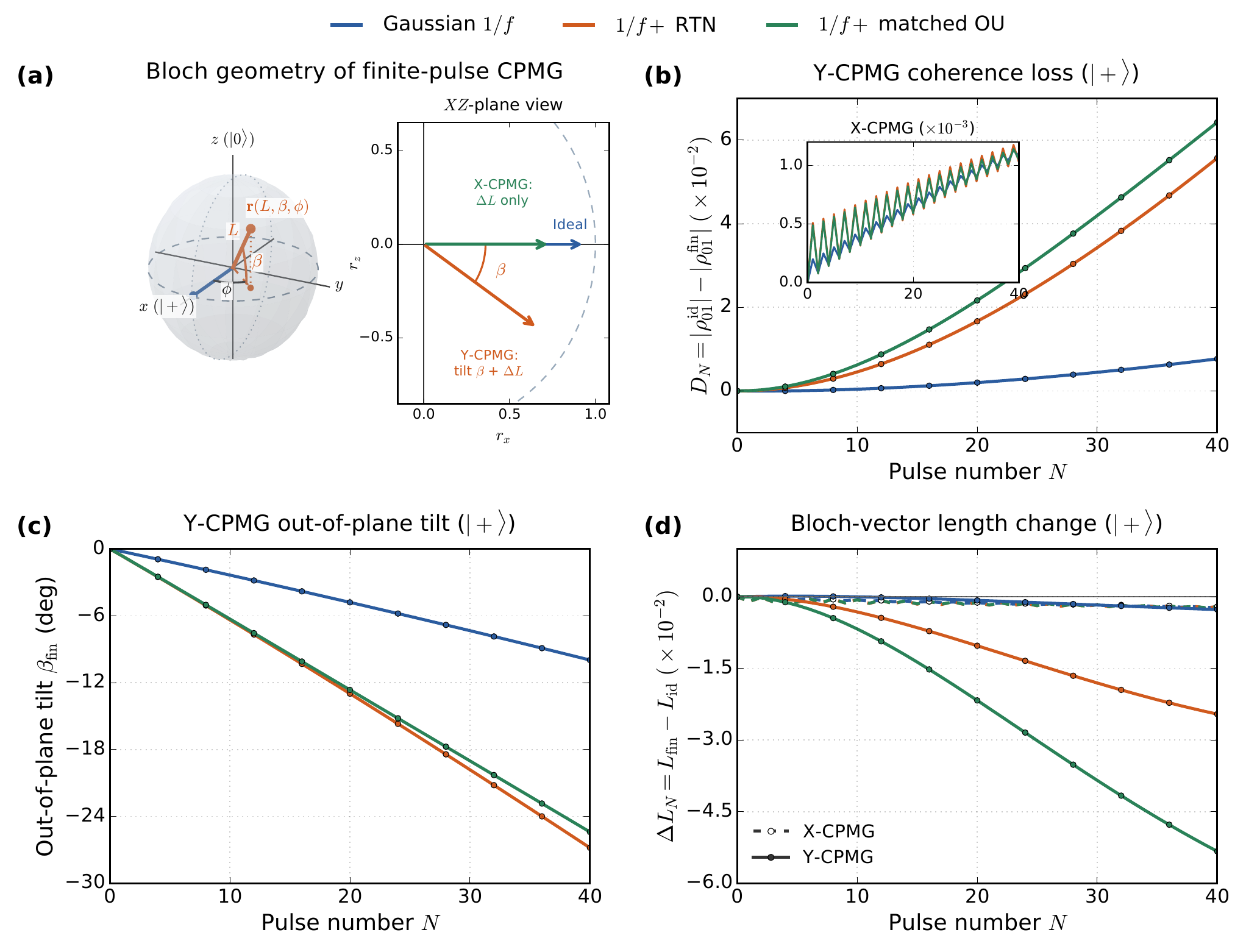}
\caption{Bloch-sphere geometry and single-state ($|+\rangle$) finite-pulse response of CPMG dynamical decoupling at the reference parameters ($\Delta\tau_p = 0.030$, $\nu/\Delta = 0.05$, $d = 100\,\mathrm{ns}$, $\tau_p = 15\,\mathrm{ns}$, $T_N = Nd$ in the ideal toggling frame). (a) Left: 3D Bloch-sphere coordinates $\mathbf{r}(L,\beta,\phi)$ showing Bloch-vector length $L$, out-of-plane elevation $\beta$, and equatorial azimuth $\phi$ (illustrated at $45^\circ$ elevation relative to the ideal $|+\rangle$ state along $+x$). Right: $XZ$-plane cross-section contrasting ideal pulses (blue), finite-pulse $X$-CPMG (green, pure $\Delta L$ contraction for the $|+\rangle$ eigenstate), and finite-pulse $Y$-CPMG (orange, combined tilt $\beta < 0$ and $\Delta L$). (b) Finite-pulse coherence loss $D_N = |\rho_{01}^{\mathrm{id}}| - |\rho_{01}^{\mathrm{fin}}|$ for $Y$-CPMG under Gaussian $1/f$ (blue), $1/f+\mathrm{RTN}$ (orange), and $1/f+\mathrm{matched\ OU}$ (green); inset shows $X$-CPMG ($\times 10^{-3}$). (c) Out-of-plane tilt $\beta_{\mathrm{fin}}$ (deg) for finite-pulse $Y$-CPMG. (d) Bloch-vector length change $\Delta L_N = L_{\mathrm{fin}} - L_{\mathrm{id}}$ for $X$-CPMG (dashed, open circles) and $Y$-CPMG (solid, filled circles).}
\label{fig:bloch_geometry}
\end{figure*}

We first examine fixed single-qubit DD sequences at the reference noise point ($\Delta\tau_p = 0.030$, $\nu/\Delta = 0.05$, $d = 100\,\mathrm{ns}$, $\tau_p = 15\,\mathrm{ns}$). Figure~\ref{fig:bloch_geometry} illustrates the Bloch-sphere geometry and stroboscopic $|+\rangle$-state evolution under finite-pulse $X$- and $Y$-CPMG up to $N = 40$ pulses ($4.0\,\mu\mathrm{s}$). Representing the ensemble-averaged Bloch vector in spherical coordinates $\mathbf{r}(L, \beta, \phi)$ [Fig.~\ref{fig:bloch_geometry}(a)], where $L = |\mathbf{r}|$ is the Bloch length and $\beta$ is the signed out-of-plane elevation angle, reveals a sharp single-state contrast between the two drive axes. Because $|+\rangle$ is an eigenstate of the $X$-CPMG drive, finite-pulse $X$-CPMG keeps $\mathbf{r}$ along $+x$ ($\beta = 0$) and produces only a minute length contraction $\Delta L_N = L_{\mathrm{fin}} - L_{\mathrm{id}}$, yielding coherence losses $D_N = |\rho_{01}^{\mathrm{id}}| - |\rho_{01}^{\mathrm{fin}}| \lesssim 1.1\times 10^{-3}$ with characteristic odd--even pulse oscillations [Fig.~\ref{fig:bloch_geometry}(b), inset]. Under $Y$-CPMG, by contrast, non-commuting longitudinal noise during each $\pi_y$ pulse tilts the Bloch vector systematically out of the equatorial plane into the $-z$ hemisphere while simultaneously contracting $L$, amplifying $D_N$ by nearly two orders of magnitude [Fig.~\ref{fig:bloch_geometry}(b)].

Separating $D_N$ into its angular tilt $\beta_{\mathrm{fin}}$ [Fig.~\ref{fig:bloch_geometry}(c)] and length change $\Delta L_N$ [Fig.~\ref{fig:bloch_geometry}(d)] exposes how non-Gaussian noise statistics act oppositely on direction and purity. Even pure Gaussian $1/f$ noise generates a substantial systematic tilt ($\beta_{\mathrm{fin}} = -9.97^\circ$ at $N=40$, $L = 0.838$). Adding discrete RTN amplifies the tilt to $\beta_{\mathrm{fin}} = -26.82^\circ$ ($L = 0.807$), whereas replacing RTN with spectrally matched OU yields a slightly \emph{smaller} tilt magnitude ($\beta_{\mathrm{fin}} = -25.40^\circ$) but a markedly \emph{stronger} length contraction ($L = 0.779$, $|\Delta L_{40}|$ more than twice that of $1/f+\mathrm{RTN}$). Consequently, $1/f+\mathrm{matched\ OU}$ suffers a larger net coherence loss $D_N$ than $1/f+\mathrm{RTN}$ across the entire pulse train.

This opposite splitting of tilt and length contraction has a transparent physical origin in the isolated quasistatic limit of the quadratic finite-pulse phase response. During a finite square $\pi_y$ pulse of Rabi frequency $\Omega = \pi/\tau_p$ under a static longitudinal detuning $\xi$, the effective rotation angle acquires a leading quadratic correction $\propto \xi^2/\Omega^2$, accumulating a net rotation $\theta_N \simeq a N \xi^2$ over $N$ pulses. For isolated symmetric binary RTN ($\xi_R = \pm\Delta$), $\xi_R^2 = \Delta^2$ is \emph{deterministic} with zero variance, so all realizations experience the same coherent rotation angle $e^{iaN\Delta^2}$ without additional dephasing spread. For isolated spectrally matched Gaussian OU ($\xi_{\mathrm{OU}} \sim \mathcal{N}(0,\Delta^2)$), $\xi_{\mathrm{OU}}^2$ fluctuates broadly across the ensemble ($\langle e^{iaN\xi_{\mathrm{OU}}^2}\rangle = (1 - 2iaN\Delta^2)^{-1/2}$), converting part of the quadratic bias into ensemble dephasing that shrinks $L$ while slightly reducing the mean tilt angle $|\beta_{\mathrm{fin}}|$.

\begin{figure*}[t]
\centering
\includegraphics[width=\textwidth]{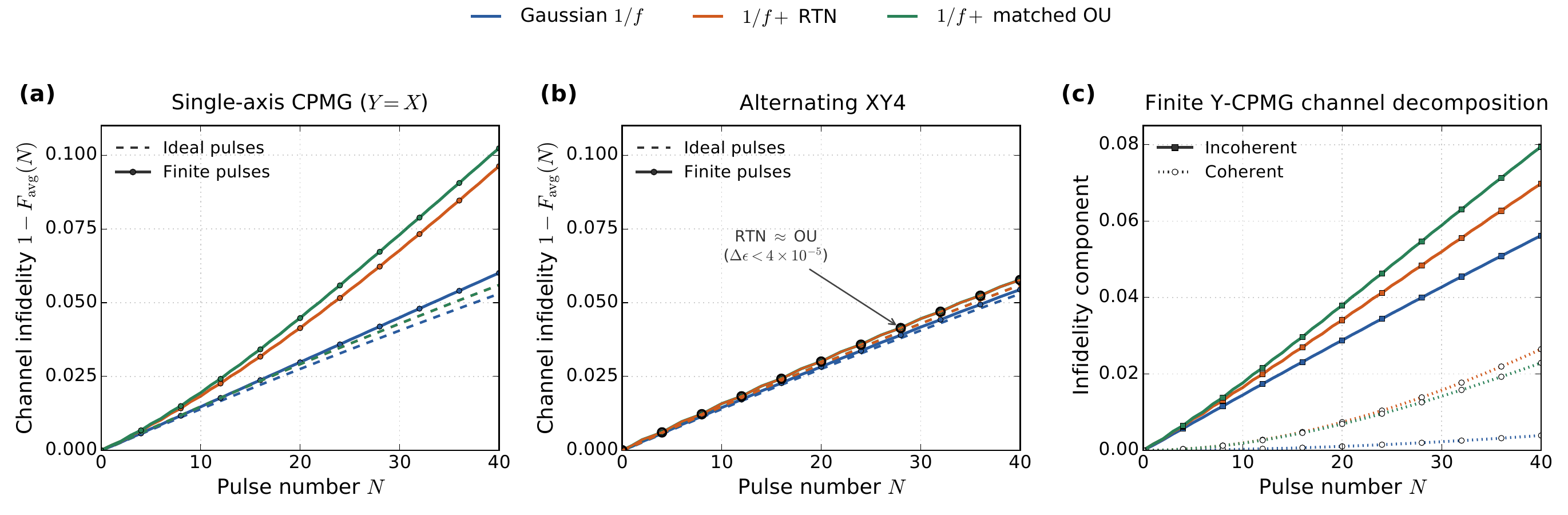}
\caption{Full-channel average infidelity and operational coherent--incoherent decomposition for fixed DD sequences at the reference parameters of Fig.~\ref{fig:bloch_geometry} ($\Delta\tau_p = 0.030$, $\nu/\Delta = 0.05$), reconstructed from four-state toggling-frame tomography. (a) Single-axis CPMG channel infidelity $1 - F_{\mathrm{avg}}(N)$ for ideal instantaneous pulses (dashed) versus finite-width pulses (solid with circles); $Z(\pi/2)$ conjugation symmetry renders $X$- and $Y$-CPMG identical ($Y=X$). (b) Alternating XY4 sequence plotted on the identical vertical scale, showing strong suppression of both the finite-pulse overhead and the non-Gaussian shift ($|\Delta\epsilon_{\mathrm{NG}}| < 4\times 10^{-5}$, open orange rings overlapping green circles). (c) Operational decomposition of finite-pulse $Y$-CPMG infidelity into residual incoherent infidelity after optimal single-qubit unitary correction ($1 - F_{\mathrm{avg}}^{\mathrm{opt}}$, solid lines with squares) and unitary-correctable coherent infidelity ($F_{\mathrm{avg}}^{\mathrm{opt}} - F_{\mathrm{avg}}$, dotted lines with open circles).}
\label{fig:channel_decomp}
\end{figure*}

Moving from single-state $|+\rangle$ readout to full-channel process tomography (Fig.~\ref{fig:channel_decomp}) removes state-specific bias and confirms the channel-level mechanism. Under pure longitudinal noise, $Z(\pi/2)$ conjugation symmetry guarantees that $X$- and $Y$-CPMG possess identical full-channel average infidelities $1 - F_{\mathrm{avg}}(N)$ (verified numerically to $< 3\times 10^{-9}$), proving that the near-invariance of $|+\rangle$ under $X$-CPMG [Fig.~\ref{fig:bloch_geometry}(b)] is a single-state artifact: the full $X$-CPMG channel carries the exact same coherent rotation about the $X$-axis ($\sim 0.41\,\mathrm{rad}$ at $N=40$ for $1/f+\mathrm{OU}$) as $Y$-CPMG carries about $Y$. At $N=40$, finite pulses raise the $Y$-CPMG infidelity from $0.0559$ (ideal) to $0.0963$ ($1/f+\mathrm{RTN}$) and $0.1024$ ($1/f+\mathrm{matched\ OU}$), yielding a \emph{negative} non-Gaussian infidelity shift $\Delta\epsilon_{\mathrm{NG}} = \epsilon_{1/f+\mathrm{RTN}} - \epsilon_{1/f+\mathrm{OU}} = -0.61\%$ [Fig.~\ref{fig:channel_decomp}(a)].

Replacing single-axis CPMG with the phase-alternating XY4 sequence [Fig.~\ref{fig:channel_decomp}(b), plotted on the identical vertical scale] cancels the leading finite-pulse axis errors: at $N=40$, XY4 reduces the finite-pulse overhead to $1.7\times 10^{-3}$ for both models ($\epsilon_{1/f+\mathrm{RTN}} = 0.05770$ vs. $\epsilon_{1/f+\mathrm{OU}} = 0.05774$) and suppresses the RTN--OU contrast to $\Delta\epsilon_{\mathrm{NG}} = -3.74\times 10^{-5}$, about $163$-fold below its single-axis CPMG magnitude. Figure~\ref{fig:channel_decomp}(c) completes the physical picture via the operational optimal-unitary decomposition [Eq.~\eqref{eq:F_opt}] of finite $Y$-CPMG: $1/f+\mathrm{RTN}$ carries a \emph{larger} unitary-correctable coherent error component ($\epsilon_{\mathrm{coh}} = 0.0265$ vs. $0.0228$ for OU at $N=40$) but a markedly \emph{smaller} residual incoherent component ($\epsilon_{\mathrm{incoh}} = 0.0698$ vs. $0.0796$ for OU). Thus, while fixed-$d$ protocols isolate cumulative pulse-error scaling (in contrast to fixed-total-time $T$ protocols that trade interpulse dephasing against pulse-error accumulation), full-channel diagnostics reveal that Gaussian OU surrogates systematically mispredict both the total infidelity and the coherent--incoherent balance of discrete RTN.

\subsection{PTM parameter mapping and $1/f$--RTN interplay}
\label{subsec:ptm_mapping}

\begin{figure*}[t]
\centering
\includegraphics[width=0.92\textwidth]{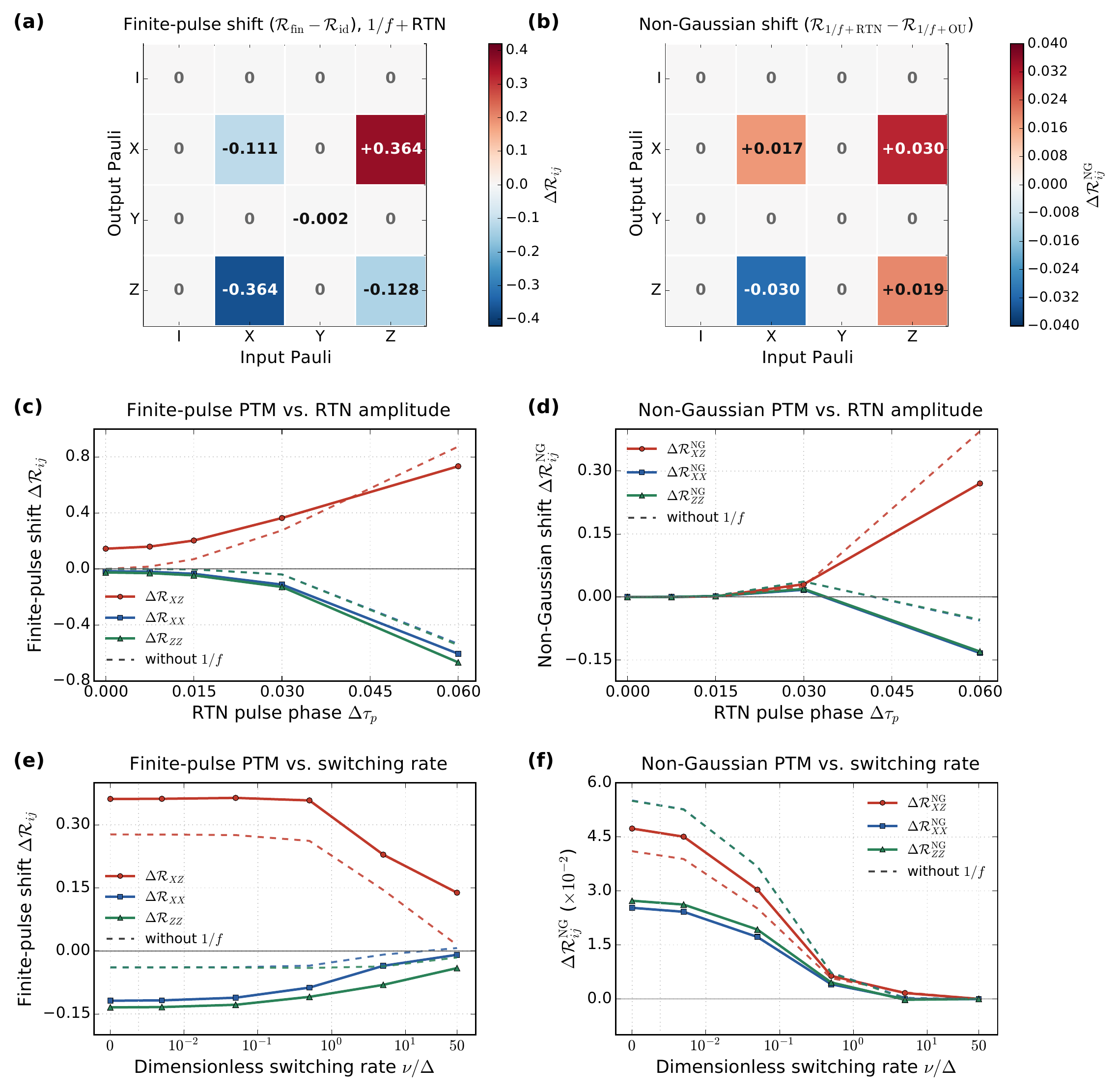}
\caption{Error Pauli transfer matrix (PTM) structure and dimensionless RTN parameter scans for finite-pulse $Y$-CPMG at $N = 40$ ($T_{40} = 4.0\,\mu\mathrm{s}$). (a) Finite-pulse shift $\Delta\mathcal{R}_{ij} = \mathcal{R}^{\mathrm{fin}}_{ij} - \mathcal{R}^{\mathrm{id}}_{ij}$ for $1/f+\mathrm{RTN}$ at the reference point ($\Delta\tau_p = 0.030$, $\nu/\Delta = 0.05$). (b) Non-Gaussian shift $\Delta\mathcal{R}^{\mathrm{NG}}_{ij} = \mathcal{R}_{1/f+\mathrm{RTN},ij} - \mathcal{R}_{1/f+\mathrm{OU},ij}$ at the same point. (c),(d) RTN amplitude scan versus dimensionless coupling $\Delta\tau_p$ at fixed $\nu = 0.1\,\mu\mathrm{s}^{-1}$ tracking $\Delta\mathcal{R}_{XZ}$ (red circles), $\Delta\mathcal{R}_{XX}$ (blue squares), and $\Delta\mathcal{R}_{ZZ}$ (green triangles). (e),(f) Switching-rate scan versus dimensionless rate $\nu/\Delta$ at fixed $\Delta\tau_p = 0.030$ (the static limit $\nu/\Delta = 0$ is separated by the vertical dotted break). In all four panels (c)--(f), solid and dashed curves include and omit the Gaussian $1/f$ background, respectively; panels (c),(e) show the finite-minus-ideal RTN shift $\Delta\mathcal{R}_{ij}$, and panels (d),(f) show the finite-pulse RTN-minus-OU non-Gaussian shift $\Delta\mathcal{R}^{\mathrm{NG}}_{ij}$ ($\times 10^{-2}$ in (f)).}
\label{fig:ptm_scans}
\end{figure*}

To map how microscopic TLF parameters $(\Delta\tau_p, \nu/\Delta)$ govern the full noisy quantum channel and to test whether $1/f$ and RTN effects can be treated separately, Fig.~\ref{fig:ptm_scans} resolves the $4\times 4$ error PTM $\mathcal{R}_{ij}$ of finite-pulse $Y$-CPMG at $N = 40$. At the reference point ($\Delta\tau_p = 0.030$, $\nu/\Delta = 0.05$), the finite-pulse shift $\Delta\mathcal{R}_{ij} = \mathcal{R}^{\mathrm{fin}}_{ij} - \mathcal{R}^{\mathrm{id}}_{ij}$ for $1/f+\mathrm{RTN}$ [Fig.~\ref{fig:ptm_scans}(a)] is concentrated strictly in the $XZ$ subspace: large antisymmetric off-diagonal elements ($\Delta\mathcal{R}_{XZ} = -\Delta\mathcal{R}_{ZX} = +0.364$) signal the effective coherent $Y$-axis rotation, accompanied by diagonal reductions ($\Delta\mathcal{R}_{XX} = -0.111$, $\Delta\mathcal{R}_{ZZ} = -0.128$, while $\Delta\mathcal{R}_{YY} = -0.002$ remains nearly untouched). The corresponding non-Gaussian shift $\Delta\mathcal{R}^{\mathrm{NG}}_{ij} = \mathcal{R}_{1/f+\mathrm{RTN},ij} - \mathcal{R}_{1/f+\mathrm{OU},ij}$ [Fig.~\ref{fig:ptm_scans}(b)] selectively populates the same $XZ$ block ($\Delta\mathcal{R}^{\mathrm{NG}}_{XZ} = -\Delta\mathcal{R}^{\mathrm{NG}}_{ZX} = +0.030$, $\Delta\mathcal{R}^{\mathrm{NG}}_{XX} = +0.017$, $\Delta\mathcal{R}^{\mathrm{NG}}_{ZZ} = +0.019$), directly visualizing the simultaneous coherent enhancement and higher diagonal survival of RTN relative to matched OU.

Scanning the dimensionless RTN coupling $\Delta\tau_p \in [0, 0.060]$ at fixed $\nu = 0.1\,\mu\mathrm{s}^{-1}$ [Figs.~\ref{fig:ptm_scans}(c),(d)] uncovers a striking strong-coupling sign reversal. Whereas the finite-pulse shift $\Delta\mathcal{R}_{ij}$ grows monotonically from the pure-$1/f$ baseline at $\Delta\tau_p = 0$ [Fig.~\ref{fig:ptm_scans}(c)], the diagonal non-Gaussian shifts $\Delta\mathcal{R}^{\mathrm{NG}}_{XX,ZZ}$ rise to a modest positive peak near $\Delta\tau_p = 0.030$ and then \emph{reverse sign}, dropping to $\approx -0.13$ at $\Delta\tau_p = 0.060$ [Fig.~\ref{fig:ptm_scans}(d)]. In the composite channel at $\Delta\tau_p = 0.060$, replacing matched OU with RTN increases the unitary-correctable coherent infidelity by $0.1004$ while reducing the residual incoherent infidelity by $0.0567$, yielding a net infidelity increase of $+0.0437$ ($F_{\mathrm{avg}}^{\mathrm{RTN}} - F_{\mathrm{avg}}^{\mathrm{OU}} = -0.0437$): once the coherent $Y$-axis rotation becomes large ($\Delta\mathcal{R}_{XZ} = +0.734$), its diagonal penalty overtakes the incoherent variance penalty of matched OU. Conversely, scanning the dimensionless switching rate $\nu/\Delta \in [0, 50]$ at fixed $\Delta\tau_p = 0.030$ [Figs.~\ref{fig:ptm_scans}(e),(f)] traces the full crossover from the quasi-static plateau ($\nu/\Delta \lesssim 0.05$, where non-Gaussianity peaks) into the fast-switching motional-narrowing regime ($\nu/\Delta \gg 1$), where $\Delta\mathcal{R}_{ij}$ relaxes back toward the pure-$1/f$ value and $\Delta\mathcal{R}^{\mathrm{NG}}_{ij}$ is suppressed by nearly three orders of magnitude (down to $6.8\times 10^{-5}$ at $\nu/\Delta = 50$, vanishing on the plotted scale).

Crucially, comparing the solid curves (with $1/f$) against the exact isolated RTN$-$OU dashed curves (\texttt{without $1/f$}) in Figs.~\ref{fig:ptm_scans}(d) and \ref{fig:ptm_scans}(f) exposes a pronounced $1/f$--RTN interplay: on the quasi-static plateau ($\nu/\Delta \to 0$), the $1/f$ background suppresses $\Delta\mathcal{R}^{\mathrm{NG}}_{XX,ZZ}$ by roughly a factor of two while \emph{enhancing} $\Delta\mathcal{R}^{\mathrm{NG}}_{XZ}$, whereas at strong coupling ($\Delta\tau_p = 0.060$) it damps $\Delta\mathcal{R}^{\mathrm{NG}}_{XZ}$ (from $+0.40$ to $+0.27$) and more than doubles the negative diagonal shift (from $-0.055$ to $-0.13$). To test rigorously whether $1/f$ and RTN can be evolved separately and recombined, we audited the exact joint PTM $\mathcal{R}_{G+R}$ against both an additive approximation ($\mathcal{R}_G + \mathcal{R}_R - \mathbf{I}$) and a symmetrized multiplicative channel composition ($\frac{1}{2}[\mathcal{R}_G\mathcal{R}_R + \mathcal{R}_R\mathcal{R}_G]$). Under \emph{ideal} pulses, pure longitudinal noise commutes and the multiplicative composition is exact to machine precision ($\max|\mathrm{err}| = 2.1\times 10^{-14}$). Under \emph{finite} pulses, however, both approximations fail quantitatively: at the reference point ($\Delta\tau_p = 0.030, \nu/\Delta = 0.05$), the additive error reaches $6.39\times 10^{-2}$ ($-20\%$ error in $\epsilon_{G+R}$), while even the multiplicative composition exhibits a matrix error of $2.49\times 10^{-2}$ (non-commutativity $\|\mathcal{R}_G\mathcal{R}_R - \mathcal{R}_R\mathcal{R}_G\|_{\max} = 3.98\times 10^{-2}$) and overestimates the diagonal non-Gaussian shifts $\Delta\mathcal{R}^{\mathrm{NG}}_{XX,ZZ}$ by $+55\%$ to $+67\%$. At strong coupling ($\Delta\tau_p = 0.060$), the additive approximation becomes unphysical ($\Delta\mathcal{R}_{XZ} = +1.019$, error $0.286$) and the multiplicative approximation errs by $0.117$ (missing $\Delta\mathcal{R}^{\mathrm{NG}}_{XZ}$ by $+28.5\%$ and $|\Delta\mathcal{R}^{\mathrm{NG}}_{XX}|$ by $-22.5\%$). Joint non-perturbative HEOM--SLE propagation is therefore indispensable under finite pulses.

% ==============================================================================
% SECTION IV: RANDOMIZED BENCHMARKING
% ==============================================================================
\section{Randomized Benchmarking}
\label{sec:rb}

\subsection{Finite-pulse RB decay and cross-gate memory}
\label{subsec:rb_memory}

\begin{figure*}[t]
\centering
\includegraphics[width=\textwidth]{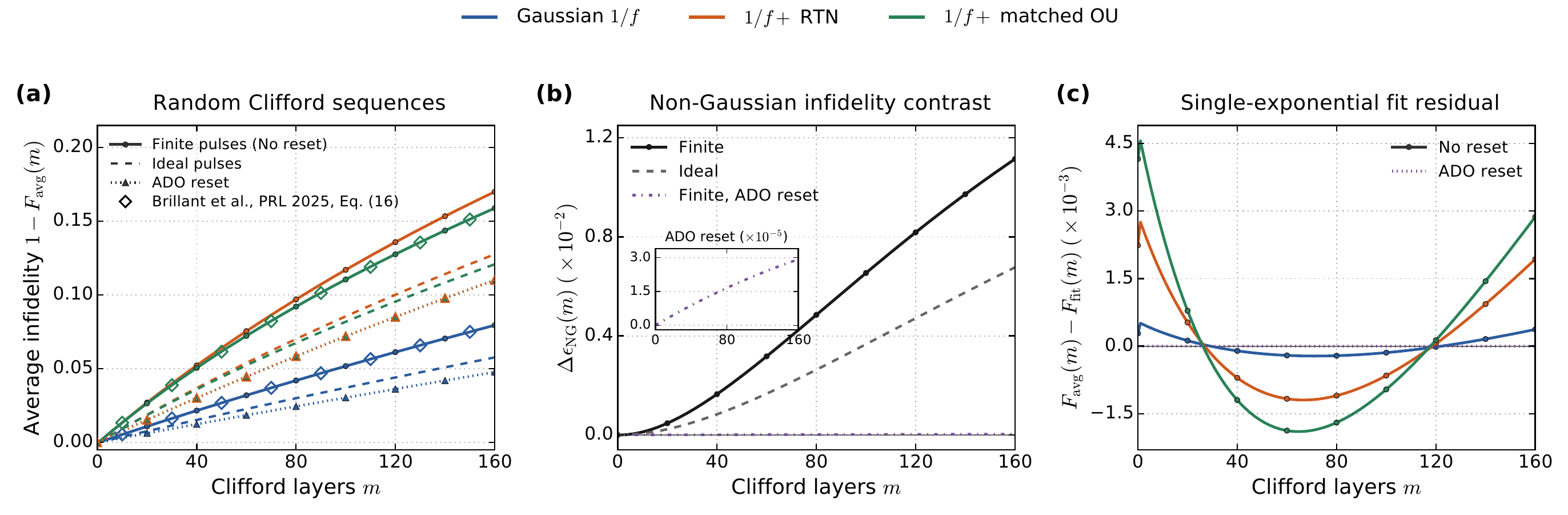}
\caption{Deterministic 160-layer ($2.4\,\mu\mathrm{s}$) \texttt{PhasedXZ} randomized benchmarking under composite $1/f$ and RTN noise at the reference parameters ($\Delta\tau_p = 0.030$, $\nu/\Delta = 0.05$, $\tau_g = \tau_p = 15\,\mathrm{ns}$). (a) Sequence-averaged infidelity $1 - F_{\mathrm{avg}}(m)$ for continuous finite pulses (\texttt{No reset}, solid with circles), ideal instantaneous pulses (dashed), per-layer environment memory reset (\texttt{ADO reset}, dotted with triangles), and the 12-node sub-slot Gaussian determinant benchmark [Eq.~\eqref{eq:brillant_det}, open diamonds] based on Brillant \textit{et al.}~\cite{brillant25}. (b) Non-Gaussian infidelity contrast $\Delta\epsilon_{\mathrm{NG}}(m) = \epsilon_{1/f+\mathrm{RTN}}(m) - \epsilon_{1/f+\mathrm{OU}}(m)$ ($\times 10^{-2}$) for finite (solid), ideal (dashed), and finite \texttt{ADO reset} (dash-dotted purple; magnified in inset, $\times 10^{-5}$). (c) Single-exponential fit residuals $F_{\mathrm{avg}}(m) - F_{\mathrm{fit}}(m)$ ($\times 10^{-3}$) comparing continuous memory evolution (\texttt{No reset}, solid) against Markovianized decay (\texttt{ADO reset}, dotted).}
\label{fig:rb160}
\end{figure*}

We now apply the deterministic RB-HEOM protocol to 160-layer ($2.4\,\mu\mathrm{s}$, $\tau_g = \tau_p = 15\,\mathrm{ns}$) random \texttt{PhasedXZ} Clifford circuits at the identical reference noise parameters ($\Delta\tau_p = 0.030$, $\nu/\Delta = 0.05$). Figure~\ref{fig:rb160}(a) displays the ensemble-averaged infidelity $1 - F_{\mathrm{avg}}(m)$ across all three noise models, contrasting continuous finite-pulse evolution (\texttt{No reset}, solid lines with circles), instantaneous ideal pulses (dashed lines), per-layer environment memory reset (\texttt{ADO reset}, dotted lines with triangles), and the analytical continuous-time Gaussian determinant benchmark of Brillant \textit{et al.}~\cite{brillant25} [Eq.~\eqref{eq:brillant_det} with our \texttt{PhasedXZ} kernel, open diamonds].

Three major quantitative findings emerge from Fig.~\ref{fig:rb160}. First, in the Gaussian limits (\texttt{Gaussian $1/f$} and \texttt{$1/f+$ matched OU}), our finite-pulse RB-HEOM curves agree closely with the 12-node Gaussian determinant benchmark [Eq.~\eqref{eq:brillant_det}]: at $m = 160$, the determinant agrees with the matched-OU infidelity ($\epsilon_{G+O} = 0.1589$) to $0.134\%$ (residual $2.13\times 10^{-4}$) and with the pure-$1/f$ infidelity ($\epsilon_G = 0.0795$) to $2.2\times 10^{-6}$, providing a stringent cross-validation of both the deterministic MPS recursion and the closed-form \texttt{PhasedXZ} overlap constants in Eq.~\eqref{eq:phasedxz_F_constants}. For \texttt{$1/f+$ RTN}, however, the exact RB-HEOM infidelity reaches $\epsilon_{G+R} = 0.1700$, whose discrepancy from the Gaussian determinant is $1.136\times 10^{-2}$---$53.2$ times the matched-OU discrepancy---because the Fredholm determinant captures only second-order noise cumulants.

Second, finite-duration pulses substantially amplify both the total RB error and its non-Gaussian sensitivity. At $m = 160$, replacing instantaneous pulses with $15\,\mathrm{ns}$ square pulses increases $\epsilon_{G+R}$ from $0.1276$ to $0.1700$ and amplifies the non-Gaussian infidelity contrast $\Delta\epsilon_{\mathrm{NG}}(m) = \epsilon_{1/f+\mathrm{RTN}}(m) - \epsilon_{1/f+\mathrm{OU}}(m)$ by $1.65\times$, from $+0.68\%$ (ideal) to $+1.11\%$ (finite) [Fig.~\ref{fig:rb160}(b)].

Third, applying the per-layer ADO memory reset $\mathcal{Q}$ [Eq.~\eqref{eq:ado_reset}] dramatically alters the decay: it reduces $\epsilon_{G+R}(160)$ from $0.1700$ to $0.1102$ and collapses the non-Gaussian contrast $\Delta\epsilon_{\mathrm{NG}}(160)$ by $\sim 380\times$, from $+1.11\times 10^{-2}$ down to $+2.93\times 10^{-5}$ [Fig.~\ref{fig:rb160}(b), inset], rendering the \texttt{ADO reset} RTN and OU curves visually indistinguishable in Fig.~\ref{fig:rb160}(a). Simultaneously, the single-exponential fit residuals $F_{\mathrm{avg}}(m) - F_{\mathrm{fit}}(m)$ (fitting $F_{\mathrm{fit}}(m) = A p^m + \frac{1}{2}$) in Fig.~\ref{fig:rb160}(c) exhibit pronounced U-shaped non-exponential curvature under continuous memory evolution ($\max|\mathrm{res}| = 2.76\times 10^{-3}$ for $1/f+\mathrm{RTN}$ and $4.52\times 10^{-3}$ for $1/f+\mathrm{OU}$), which disappears almost completely under \texttt{ADO reset}. Notably, separate-source channel estimation fails in RB \emph{even for ideal instantaneous pulses}: at $m = 160$, the polarization-product estimate $F_{\mathrm{mult}} = [1 + (2F_G - 1)(2F_R - 1)]/2$ gives $0.86532$ versus the joint $0.87238$ for ideal pulses, and $0.81724$ versus the joint $0.82997$ for finite pulses (underestimating the finite-pulse single-exponential fit residual by a factor of $5.8$, $4.75\times 10^{-4}$ vs. $2.76\times 10^{-3}$), because sequential random-circuit averaging generates a $4\Delta^2\sigma_G^2$ variance cross-term that couples the two noise sources non-multiplicatively.

\subsection{Fixed versus randomized circuit sensitivity}
\label{subsec:fixed_vs_rb}

Comparing Sections~\ref{sec:fixed_dd} and \ref{sec:rb} reveals a striking reversal in the sign of the non-Gaussian infidelity shift under the \emph{exact same} microscopic noise parameters ($\Delta\tau_p = 0.030$, $\nu/\Delta = 0.05$): fixed single-axis $Y$-CPMG exhibits a \emph{negative} non-Gaussian shift ($\Delta\epsilon_{\mathrm{NG}} = -0.61\%$ at $N=40$, $4.0\,\mu\mathrm{s}$), whereas randomized \texttt{PhasedXZ} Clifford RB exhibits a \emph{positive} non-Gaussian shift ($\Delta\epsilon_{\mathrm{NG}} = +1.11\%$ at $m=160$, $2.4\,\mu\mathrm{s}$). Crucially, this sign reversal already holds at the common total duration $2.4\,\mu\mathrm{s}$, where finite-pulse $Y$-CPMG ($N = 24$) yields $\Delta\epsilon_{\mathrm{NG}} = -0.427$ percentage points versus $+1.115$ percentage points for RB ($m = 160$). Although the two protocols still differ in pulse count and average microwave-on duty ($15\%$ for $d=100\,\mathrm{ns}$ CPMG versus $83.3\%$ on average for \texttt{PhasedXZ} RB, since 4 of the 24 Clifford gates are zero-amplitude virtual-$Z$ slots), the opposite sign of $\Delta\epsilon_{\mathrm{NG}}$ reflects how each protocol processes higher-order noise cumulants.

In fixed single-axis $Y$-CPMG, repeated identical $\pi_y$ pulses coherently accumulate the quadratic detuning error $\propto N\xi^2$ along a fixed axis. In the isolated quasistatic limit at moderate coupling ($\Delta\tau_p = 0.030$), the deterministic $\xi_R^2 = \Delta^2$ of binary RTN concentrates error into a coherent rotation while sparing the qubit from the broad incoherent $\xi_{\mathrm{OU}}^2$ variance of Gaussian OU, making $1/f+\mathrm{RTN}$ \emph{less} damaging in total infidelity than $1/f+\mathrm{OU}$ ($\Delta\epsilon_{\mathrm{NG}} < 0$). In randomized \texttt{PhasedXZ} RB, by contrast, random Clifford gates continuously rotate the toggling-frame noise axis across all three Bloch directions, preventing systematic coherent accumulation along a single axis while exposing the circuit to low-frequency cross-gate correlations. In the isolated quasistatic limit, a slow Gaussian OU process has heavier probability weight near $\xi \approx 0$ (and a slower, more curved survival tail via Jensen's inequality, $\langle e^{-\alpha \xi^2}\rangle = (1+2\alpha\Delta^2)^{-1/2}$ versus $e^{-\alpha\Delta^2}$ for binary $\xi_R = \pm\Delta$), so the Gaussian OU ensemble retains a higher survival fidelity at large accumulated phase variance than fixed-amplitude binary RTN. Consequently, $1/f+\mathrm{RTN}$ decays \emph{faster} than $1/f+\mathrm{OU}$ in RB ($\Delta\epsilon_{\mathrm{NG}} > 0$), while $1/f+\mathrm{OU}$ displays stronger convex non-exponential curvature in Fig.~\ref{fig:rb160}(c).

% ==============================================================================
% SECTION V: DISCUSSION AND CONCLUSION
% ==============================================================================
\section{Discussion and Conclusion}
\label{sec:conclusion}

Our results have direct practical implications for noise spectroscopy, error budgeting, and circuit-level modeling in superconducting quantum processors. First, standard two-point noise spectroscopy (which reconstructs only the PSD $S(\omega)$) cannot predict either the magnitude or even the \emph{sign} of the error shift introduced by a strongly coupled discrete fluctuator when moving between dynamical decoupling and randomized benchmarking protocols. Because $1/f+\mathrm{RTN}$ and $1/f+\mathrm{matched\ OU}$ produce opposite coherent--incoherent partitions in single-axis CPMG and opposite-sign infidelity shifts in CPMG versus RB, combining full-channel DD tomography with RB decay-curvature diagnostics offers a sensitive experimental route to distinguish discrete TLFs from Gaussian $1/f$ backgrounds and map microscopic parameters $(\Delta\tau_p, \nu/\Delta)$ onto macroscopic channel errors. Second, the quantitative failure of additive and multiplicative separate-channel approximations under finite pulses (in DD) and even ideal pulses (in RB) underscores that composite low-frequency environments must be propagated jointly rather than patched together from independent single-source error rates.

From a methodological standpoint, the HEOM--SLE and RB-HEOM frameworks establish a scalable, sampling-free bridge between microscopic dissipative dynamics and circuit-level benchmarking. While our current implementation uses the Google \texttt{PhasedXZ} single-slot compilation, the Virtual-$Z$ symmetry and deterministic RB-HEOM recursion are decoupled from any specific gate decomposition and adapt straightforwardly to alternative native single-qubit Clifford architectures such as IBM and USTC superconducting processors~\cite{mckay17,gao25}. Looking ahead, three natural extensions merit investigation: (i) incorporating high-frequency transverse ($X$-type) two-level systems operating in the resonant energy-relaxation regime~\cite{muller19,spiecker23,spiecker24}; (ii) generalizing the Markovian RTN generator to non-exponential waiting-time distributions via phase-type or semi-Markov renewal expansions; and (iii) extending the deterministic tensor-network recursion to two-qubit cross-entropy benchmarking (XEB)~\cite{arute19,morvan24} and entangling gates to supply microscopic, non-Markovian channel inputs for quantum error mitigation (QEM)~\cite{kim23utility} and quantum error correction (QEC)~\cite{google23qec,google25willow}.

In summary, we have developed a non-perturbative HEOM--SLE matrix product state solver and a deterministic RB-HEOM protocol to simulate single-qubit fixed and randomized superconducting circuits under composite $1/f$ and random telegraph noise. By benchmarking against spectrally matched Gaussian OU environments and recent analytical Gaussian RB theory, we demonstrated that finite control pulses, coherent--incoherent channel structure, and cross-gate environmental memory jointly govern non-Gaussian error accumulation in a strongly circuit-dependent manner.

\begin{acknowledgments}
We thank Ruixia Wang (Beijing Academy of Quantum Information Sciences) and Shuo Zhou (Peking University) for helpful discussions. This work was supported by the CCF--QuantumCTek Quantum Computing Research Fund (Grant No.~CCF-QC2025009).
\end{acknowledgments}

\section*{Data Availability}
The numerical data and simulation scripts supporting the findings of this study are available from the corresponding author upon reasonable request.

\bibliography{quantum_3}

%aipnum4-2.bst 2019-01-14 (MD) hand-edited version of apsrev4-1.bst
\begin{thebibliography}{51}%
\makeatletter
\providecommand \@ifxundefined [1]{%
 \@ifx{#1\undefined}
}%
\providecommand \@ifnum [1]{%
 \ifnum #1\expandafter \@firstoftwo
 \else \expandafter \@secondoftwo
 \fi
}%
\providecommand \@ifx [1]{%
 \ifx #1\expandafter \@firstoftwo
 \else \expandafter \@secondoftwo
 \fi
}%
\providecommand \natexlab [1]{#1}%
\providecommand \enquote  [1]{``#1''}%
\providecommand \bibnamefont  [1]{#1}%
\providecommand \bibfnamefont [1]{#1}%
\providecommand \citenamefont [1]{#1}%
\providecommand \href@noop [0]{\@secondoftwo}%
\providecommand \href [0]{\begingroup \@sanitize@url \@href}%
\providecommand \@href[1]{\@@startlink{#1}\@@href}%
\providecommand \@@href[1]{\endgroup#1\@@endlink}%
\providecommand \@sanitize@url [0]{\catcode `\\12\catcode `\$12\catcode
  `\&12\catcode `\#12\catcode `\^12\catcode `\_12\catcode `\%12\relax}%
\providecommand \@@startlink[1]{}%
\providecommand \@@endlink[0]{}%
\providecommand \url  [0]{\begingroup\@sanitize@url \@url }%
\providecommand \@url [1]{\endgroup\@href {#1}{\urlprefix }}%
\providecommand \urlprefix  [0]{URL }%
\providecommand \Eprint [0]{\href }%
\providecommand \doibase [0]{https://doi.org/}%
\providecommand \selectlanguage [0]{\@gobble}%
\providecommand \bibinfo  [0]{\@secondoftwo}%
\providecommand \bibfield  [0]{\@secondoftwo}%
\providecommand \translation [1]{[#1]}%
\providecommand \BibitemOpen [0]{}%
\providecommand \bibitemStop [0]{}%
\providecommand \bibitemNoStop [0]{.\EOS\space}%
\providecommand \EOS [0]{\spacefactor3000\relax}%
\providecommand \BibitemShut  [1]{\csname bibitem#1\endcsname}%
\let\auto@bib@innerbib\@empty
%</preamble>
\bibitem [{\citenamefont {Paladino}\ \emph {et~al.}(2014)\citenamefont
  {Paladino}, \citenamefont {Galperin}, \citenamefont {Falci},\ and\
  \citenamefont {Altshuler}}]{Paladino19}%
  \BibitemOpen
  \bibfield  {author} {\bibinfo {author} {\bibfnamefont {E.}~\bibnamefont
  {Paladino}}, \bibinfo {author} {\bibfnamefont {Y.~M.}\ \bibnamefont
  {Galperin}}, \bibinfo {author} {\bibfnamefont {G.}~\bibnamefont {Falci}},\
  and\ \bibinfo {author} {\bibfnamefont {B.~L.}\ \bibnamefont {Altshuler}},\
  }\bibfield  {title} {\enquote {\bibinfo {title} {$1/f$ noise: Implications
  for solid-state quantum information},}\ }\href
  {https://doi.org/10.1103/RevModPhys.86.361} {\bibfield  {journal} {\bibinfo
  {journal} {Rev. Mod. Phys.}\ }\textbf {\bibinfo {volume} {86}},\ \bibinfo
  {pages} {361--418} (\bibinfo {year} {2014})}\BibitemShut {NoStop}%
\bibitem [{\citenamefont {Ithier}\ \emph {et~al.}(2005)\citenamefont {Ithier},
  \citenamefont {Collin}, \citenamefont {Joyez}, \citenamefont {Meeson},
  \citenamefont {Vion}, \citenamefont {Esteve}, \citenamefont {Chiarello},
  \citenamefont {Shnirman}, \citenamefont {Makhlin}, \citenamefont {Schriefl},\
  and\ \citenamefont {Sch\"on}}]{ithier05}%
  \BibitemOpen
  \bibfield  {author} {\bibinfo {author} {\bibfnamefont {G.}~\bibnamefont
  {Ithier}}, \bibinfo {author} {\bibfnamefont {E.}~\bibnamefont {Collin}},
  \bibinfo {author} {\bibfnamefont {P.}~\bibnamefont {Joyez}}, \bibinfo
  {author} {\bibfnamefont {P.~J.}\ \bibnamefont {Meeson}}, \bibinfo {author}
  {\bibfnamefont {D.}~\bibnamefont {Vion}}, \bibinfo {author} {\bibfnamefont
  {D.}~\bibnamefont {Esteve}}, \bibinfo {author} {\bibfnamefont
  {F.}~\bibnamefont {Chiarello}}, \bibinfo {author} {\bibfnamefont
  {A.}~\bibnamefont {Shnirman}}, \bibinfo {author} {\bibfnamefont
  {Y.}~\bibnamefont {Makhlin}}, \bibinfo {author} {\bibfnamefont
  {J.}~\bibnamefont {Schriefl}},\ and\ \bibinfo {author} {\bibfnamefont
  {G.}~\bibnamefont {Sch\"on}},\ }\bibfield  {title} {\enquote {\bibinfo
  {title} {Decoherence in a superconducting quantum bit circuit},}\ }\href@noop
  {} {\bibfield  {journal} {\bibinfo  {journal} {Phys.~Rev.~B}\ }\textbf
  {\bibinfo {volume} {72}},\ \bibinfo {pages} {134519} (\bibinfo {year}
  {2005})}\BibitemShut {NoStop}%
\bibitem [{\citenamefont {Krantz}\ \emph {et~al.}(2019)\citenamefont {Krantz},
  \citenamefont {Kjaergaard}, \citenamefont {Yan}, \citenamefont {Orlando},
  \citenamefont {Gustavsson},\ and\ \citenamefont {Oliver}}]{krantz19}%
  \BibitemOpen
  \bibfield  {author} {\bibinfo {author} {\bibfnamefont {P.}~\bibnamefont
  {Krantz}}, \bibinfo {author} {\bibfnamefont {M.}~\bibnamefont {Kjaergaard}},
  \bibinfo {author} {\bibfnamefont {F.}~\bibnamefont {Yan}}, \bibinfo {author}
  {\bibfnamefont {T.~P.}\ \bibnamefont {Orlando}}, \bibinfo {author}
  {\bibfnamefont {S.}~\bibnamefont {Gustavsson}},\ and\ \bibinfo {author}
  {\bibfnamefont {W.~D.}\ \bibnamefont {Oliver}},\ }\bibfield  {title}
  {\enquote {\bibinfo {title} {A quantum engineer{\textquotesingle}s guide to
  superconducting qubits},}\ }\href {https://doi.org/10.1063/1.5089550}
  {\bibfield  {journal} {\bibinfo  {journal} {Appl. Phys. Rev.}\ }\textbf
  {\bibinfo {volume} {6}},\ \bibinfo {pages} {021318} (\bibinfo {year}
  {2019})}\BibitemShut {NoStop}%
\bibitem [{\citenamefont {Kjaergaard}\ \emph {et~al.}(2020)\citenamefont
  {Kjaergaard}, \citenamefont {Schwartz}, \citenamefont {Braum\"{u}ller},
  \citenamefont {Krantz}, \citenamefont {Wang}, \citenamefont {Gustavsson},\
  and\ \citenamefont {Oliver}}]{kjaergaard20}%
  \BibitemOpen
  \bibfield  {author} {\bibinfo {author} {\bibfnamefont {M.}~\bibnamefont
  {Kjaergaard}}, \bibinfo {author} {\bibfnamefont {M.~E.}\ \bibnamefont
  {Schwartz}}, \bibinfo {author} {\bibfnamefont {J.}~\bibnamefont
  {Braum\"{u}ller}}, \bibinfo {author} {\bibfnamefont {P.}~\bibnamefont
  {Krantz}}, \bibinfo {author} {\bibfnamefont {J.~I.-J.}\ \bibnamefont {Wang}},
  \bibinfo {author} {\bibfnamefont {S.}~\bibnamefont {Gustavsson}},\ and\
  \bibinfo {author} {\bibfnamefont {W.~D.}\ \bibnamefont {Oliver}},\ }\bibfield
   {title} {\enquote {\bibinfo {title} {Superconducting qubits: Current state
  of play},}\ }\href {https://doi.org/10.1146/annurev-conmatphys-031119-050605}
  {\bibfield  {journal} {\bibinfo  {journal} {Ann. Rev. Condens. Matter Phys.}\
  }\textbf {\bibinfo {volume} {11}},\ \bibinfo {pages} {369--395} (\bibinfo
  {year} {2020})}\BibitemShut {NoStop}%
\bibitem [{\citenamefont {Bylander}\ \emph {et~al.}(2011)\citenamefont
  {Bylander}, \citenamefont {Gustavsson}, \citenamefont {Yan}, \citenamefont
  {Yoshihara}, \citenamefont {Harrabi}, \citenamefont {Fitch}, \citenamefont
  {Cory}, \citenamefont {Nakamura}, \citenamefont {Tsai},\ and\ \citenamefont
  {Oliver}}]{bylander11}%
  \BibitemOpen
  \bibfield  {author} {\bibinfo {author} {\bibfnamefont {J.}~\bibnamefont
  {Bylander}}, \bibinfo {author} {\bibfnamefont {S.}~\bibnamefont
  {Gustavsson}}, \bibinfo {author} {\bibfnamefont {F.}~\bibnamefont {Yan}},
  \bibinfo {author} {\bibfnamefont {F.}~\bibnamefont {Yoshihara}}, \bibinfo
  {author} {\bibfnamefont {K.}~\bibnamefont {Harrabi}}, \bibinfo {author}
  {\bibfnamefont {G.}~\bibnamefont {Fitch}}, \bibinfo {author} {\bibfnamefont
  {D.~G.}\ \bibnamefont {Cory}}, \bibinfo {author} {\bibfnamefont
  {Y.}~\bibnamefont {Nakamura}}, \bibinfo {author} {\bibfnamefont {J.-S.}\
  \bibnamefont {Tsai}},\ and\ \bibinfo {author} {\bibfnamefont {W.~D.}\
  \bibnamefont {Oliver}},\ }\bibfield  {title} {\enquote {\bibinfo {title}
  {Noise spectroscopy through dynamical decoupling with a superconducting flux
  qubit},}\ }\href {https://doi.org/10.1038/nphys1994} {\bibfield  {journal}
  {\bibinfo  {journal} {Nature Phys.}\ }\textbf {\bibinfo {volume} {7}},\
  \bibinfo {pages} {565--570} (\bibinfo {year} {2011})}\BibitemShut {NoStop}%
\bibitem [{\citenamefont {Quintana}\ \emph {et~al.}(2017)\citenamefont
  {Quintana}, \citenamefont {Chen}, \citenamefont {Sank}, \citenamefont
  {Petukhov}, \citenamefont {White}, \citenamefont {Kafri}, \citenamefont
  {Chiaro}, \citenamefont {Megrant}, \citenamefont {Barends}, \citenamefont
  {Campbell}, \citenamefont {Chen}, \citenamefont {Dunsworth}, \citenamefont
  {Fowler}, \citenamefont {Graff}, \citenamefont {Jeffrey}, \citenamefont
  {Kelly}, \citenamefont {Lucero}, \citenamefont {Mutus}, \citenamefont
  {Neeley}, \citenamefont {Neill}, \citenamefont {O'Malley}, \citenamefont
  {Roushan}, \citenamefont {Shabani}, \citenamefont {Smelyanskiy},
  \citenamefont {Vainsencher}, \citenamefont {Wenner}, \citenamefont {Neven},\
  and\ \citenamefont {Martinis}}]{quintana17}%
  \BibitemOpen
  \bibfield  {author} {\bibinfo {author} {\bibfnamefont {C.~M.}\ \bibnamefont
  {Quintana}}, \bibinfo {author} {\bibfnamefont {Y.}~\bibnamefont {Chen}},
  \bibinfo {author} {\bibfnamefont {D.}~\bibnamefont {Sank}}, \bibinfo {author}
  {\bibfnamefont {A.~G.}\ \bibnamefont {Petukhov}}, \bibinfo {author}
  {\bibfnamefont {T.~C.}\ \bibnamefont {White}}, \bibinfo {author}
  {\bibfnamefont {D.}~\bibnamefont {Kafri}}, \bibinfo {author} {\bibfnamefont
  {B.}~\bibnamefont {Chiaro}}, \bibinfo {author} {\bibfnamefont
  {A.}~\bibnamefont {Megrant}}, \bibinfo {author} {\bibfnamefont
  {R.}~\bibnamefont {Barends}}, \bibinfo {author} {\bibfnamefont
  {B.}~\bibnamefont {Campbell}}, \bibinfo {author} {\bibfnamefont
  {Z.}~\bibnamefont {Chen}}, \bibinfo {author} {\bibfnamefont {A.}~\bibnamefont
  {Dunsworth}}, \bibinfo {author} {\bibfnamefont {A.~G.}\ \bibnamefont
  {Fowler}}, \bibinfo {author} {\bibfnamefont {R.}~\bibnamefont {Graff}},
  \bibinfo {author} {\bibfnamefont {E.}~\bibnamefont {Jeffrey}}, \bibinfo
  {author} {\bibfnamefont {J.}~\bibnamefont {Kelly}}, \bibinfo {author}
  {\bibfnamefont {E.}~\bibnamefont {Lucero}}, \bibinfo {author} {\bibfnamefont
  {J.~Y.}\ \bibnamefont {Mutus}}, \bibinfo {author} {\bibfnamefont
  {M.}~\bibnamefont {Neeley}}, \bibinfo {author} {\bibfnamefont
  {C.}~\bibnamefont {Neill}}, \bibinfo {author} {\bibfnamefont {P.~J.~J.}\
  \bibnamefont {O'Malley}}, \bibinfo {author} {\bibfnamefont {P.}~\bibnamefont
  {Roushan}}, \bibinfo {author} {\bibfnamefont {A.}~\bibnamefont {Shabani}},
  \bibinfo {author} {\bibfnamefont {V.~N.}\ \bibnamefont {Smelyanskiy}},
  \bibinfo {author} {\bibfnamefont {A.}~\bibnamefont {Vainsencher}}, \bibinfo
  {author} {\bibfnamefont {J.}~\bibnamefont {Wenner}}, \bibinfo {author}
  {\bibfnamefont {H.}~\bibnamefont {Neven}},\ and\ \bibinfo {author}
  {\bibfnamefont {J.~M.}\ \bibnamefont {Martinis}},\ }\bibfield  {title}
  {\enquote {\bibinfo {title} {Observation of classical-quantum crossover of
  $1/f$ flux noise and its paramagnetic temperature dependence},}\ }\href
  {https://doi.org/10.1103/PhysRevLett.118.057702} {\bibfield  {journal}
  {\bibinfo  {journal} {Phys. Rev. Lett.}\ }\textbf {\bibinfo {volume} {118}},\
  \bibinfo {pages} {057702} (\bibinfo {year} {2017})}\BibitemShut {NoStop}%
\bibitem [{\citenamefont {Rower}\ \emph {et~al.}(2023)\citenamefont {Rower},
  \citenamefont {Ateshian}, \citenamefont {Li}, \citenamefont {Hays},
  \citenamefont {Bluvstein}, \citenamefont {Ding}, \citenamefont {Kannan},
  \citenamefont {Almanakly}, \citenamefont {Braum\"uller}, \citenamefont {Kim},
  \citenamefont {Melville}, \citenamefont {Niedzielski}, \citenamefont
  {Schwartz}, \citenamefont {Yoder}, \citenamefont {Orlando}, \citenamefont
  {Wang}, \citenamefont {Gustavsson}, \citenamefont {Grover}, \citenamefont
  {Serniak}, \citenamefont {Comin},\ and\ \citenamefont {Oliver}}]{rower23}%
  \BibitemOpen
  \bibfield  {author} {\bibinfo {author} {\bibfnamefont {D.~A.}\ \bibnamefont
  {Rower}}, \bibinfo {author} {\bibfnamefont {L.}~\bibnamefont {Ateshian}},
  \bibinfo {author} {\bibfnamefont {L.~H.}\ \bibnamefont {Li}}, \bibinfo
  {author} {\bibfnamefont {M.}~\bibnamefont {Hays}}, \bibinfo {author}
  {\bibfnamefont {D.}~\bibnamefont {Bluvstein}}, \bibinfo {author}
  {\bibfnamefont {L.}~\bibnamefont {Ding}}, \bibinfo {author} {\bibfnamefont
  {B.}~\bibnamefont {Kannan}}, \bibinfo {author} {\bibfnamefont
  {A.}~\bibnamefont {Almanakly}}, \bibinfo {author} {\bibfnamefont
  {J.}~\bibnamefont {Braum\"uller}}, \bibinfo {author} {\bibfnamefont {D.~K.}\
  \bibnamefont {Kim}}, \bibinfo {author} {\bibfnamefont {A.}~\bibnamefont
  {Melville}}, \bibinfo {author} {\bibfnamefont {B.~M.}\ \bibnamefont
  {Niedzielski}}, \bibinfo {author} {\bibfnamefont {M.~E.}\ \bibnamefont
  {Schwartz}}, \bibinfo {author} {\bibfnamefont {J.~L.}\ \bibnamefont {Yoder}},
  \bibinfo {author} {\bibfnamefont {T.~P.}\ \bibnamefont {Orlando}}, \bibinfo
  {author} {\bibfnamefont {J.~I.-J.}\ \bibnamefont {Wang}}, \bibinfo {author}
  {\bibfnamefont {S.}~\bibnamefont {Gustavsson}}, \bibinfo {author}
  {\bibfnamefont {J.~A.}\ \bibnamefont {Grover}}, \bibinfo {author}
  {\bibfnamefont {K.}~\bibnamefont {Serniak}}, \bibinfo {author} {\bibfnamefont
  {R.}~\bibnamefont {Comin}},\ and\ \bibinfo {author} {\bibfnamefont {W.~D.}\
  \bibnamefont {Oliver}},\ }\bibfield  {title} {\enquote {\bibinfo {title}
  {Evolution of $1/f$ flux noise in superconducting qubits with weak magnetic
  fields},}\ }\href@noop {} {\bibfield  {journal} {\bibinfo  {journal} {Phys.
  Rev. Lett.}\ }\textbf {\bibinfo {volume} {130}},\ \bibinfo {pages} {220602}
  (\bibinfo {year} {2023})}\BibitemShut {NoStop}%
\bibitem [{\citenamefont {Dutta}\ and\ \citenamefont {Horn}(1981)}]{dutta81}%
  \BibitemOpen
  \bibfield  {author} {\bibinfo {author} {\bibfnamefont {P.}~\bibnamefont
  {Dutta}}\ and\ \bibinfo {author} {\bibfnamefont {P.~M.}\ \bibnamefont
  {Horn}},\ }\bibfield  {title} {\enquote {\bibinfo {title} {Low-frequency
  fluctuations in solids: $1/f$ noise},}\ }\href@noop {} {\bibfield  {journal}
  {\bibinfo  {journal} {Rev. Mod. Phys.}\ }\textbf {\bibinfo {volume} {53}},\
  \bibinfo {pages} {497} (\bibinfo {year} {1981})}\BibitemShut {NoStop}%
\bibitem [{\citenamefont {Schriefl}\ \emph {et~al.}(2006)\citenamefont
  {Schriefl}, \citenamefont {Makhlin}, \citenamefont {Shnirman},\ and\
  \citenamefont {Schön}}]{schriefl06}%
  \BibitemOpen
  \bibfield  {author} {\bibinfo {author} {\bibfnamefont {J.}~\bibnamefont
  {Schriefl}}, \bibinfo {author} {\bibfnamefont {Y.}~\bibnamefont {Makhlin}},
  \bibinfo {author} {\bibfnamefont {A.}~\bibnamefont {Shnirman}},\ and\
  \bibinfo {author} {\bibfnamefont {G.}~\bibnamefont {Schön}},\ }\bibfield
  {title} {\enquote {\bibinfo {title} {Decoherence from ensembles of two-level
  fluctuators},}\ }\href@noop {} {\bibfield  {journal} {\bibinfo  {journal}
  {New J. Phys.}\ }\textbf {\bibinfo {volume} {8}},\ \bibinfo {pages} {1}
  (\bibinfo {year} {2006})}\BibitemShut {NoStop}%
\bibitem [{\citenamefont {Galperin}\ \emph {et~al.}(2006)\citenamefont
  {Galperin}, \citenamefont {Altshuler}, \citenamefont {Bergli},\ and\
  \citenamefont {Shantsev}}]{galperin06a}%
  \BibitemOpen
  \bibfield  {author} {\bibinfo {author} {\bibfnamefont {Y.~M.}\ \bibnamefont
  {Galperin}}, \bibinfo {author} {\bibfnamefont {B.~L.}\ \bibnamefont
  {Altshuler}}, \bibinfo {author} {\bibfnamefont {J.}~\bibnamefont {Bergli}},\
  and\ \bibinfo {author} {\bibfnamefont {D.~V.}\ \bibnamefont {Shantsev}},\
  }\bibfield  {title} {\enquote {\bibinfo {title} {Non-gaussian low-frequency
  noise as a source of qubit decoherence},}\ }\href@noop {} {\bibfield
  {journal} {\bibinfo  {journal} {Phys. Rev. Lett.}\ }\textbf {\bibinfo
  {volume} {96}},\ \bibinfo {pages} {097009} (\bibinfo {year}
  {2006})}\BibitemShut {NoStop}%
\bibitem [{\citenamefont {Mehmandoost}\ and\ \citenamefont
  {Dobrovitski}(2024)}]{mehmandoost24}%
  \BibitemOpen
  \bibfield  {author} {\bibinfo {author} {\bibfnamefont {M.}~\bibnamefont
  {Mehmandoost}}\ and\ \bibinfo {author} {\bibfnamefont {V.~V.}\ \bibnamefont
  {Dobrovitski}},\ }\bibfield  {title} {\enquote {\bibinfo {title} {Decoherence
  induced by a sparse bath of two-level fluctuators: Peculiar features of $1/f$
  noise in high-quality qubits},}\ }\href@noop {} {\bibfield  {journal}
  {\bibinfo  {journal} {Phys. Rev. Res.}\ }\textbf {\bibinfo {volume} {6}},\
  \bibinfo {pages} {033175} (\bibinfo {year} {2024})}\BibitemShut {NoStop}%
\bibitem [{\citenamefont {McCourt}\ \emph {et~al.}(2023)\citenamefont
  {McCourt}, \citenamefont {Neill}, \citenamefont {Lee}, \citenamefont
  {Quintana}, \citenamefont {Chen}, \citenamefont {Kelly}, \citenamefont
  {Marshall}, \citenamefont {Smelyanskiy}, \citenamefont {Dykman},
  \citenamefont {Korotkov}, \citenamefont {Chuang},\ and\ \citenamefont
  {Petukhov}}]{mcCourt23}%
  \BibitemOpen
  \bibfield  {author} {\bibinfo {author} {\bibfnamefont {T.}~\bibnamefont
  {McCourt}}, \bibinfo {author} {\bibfnamefont {C.}~\bibnamefont {Neill}},
  \bibinfo {author} {\bibfnamefont {K.}~\bibnamefont {Lee}}, \bibinfo {author}
  {\bibfnamefont {C.}~\bibnamefont {Quintana}}, \bibinfo {author}
  {\bibfnamefont {Y.}~\bibnamefont {Chen}}, \bibinfo {author} {\bibfnamefont
  {J.}~\bibnamefont {Kelly}}, \bibinfo {author} {\bibfnamefont
  {J.}~\bibnamefont {Marshall}}, \bibinfo {author} {\bibfnamefont {V.~N.}\
  \bibnamefont {Smelyanskiy}}, \bibinfo {author} {\bibfnamefont {M.~I.}\
  \bibnamefont {Dykman}}, \bibinfo {author} {\bibfnamefont {A.}~\bibnamefont
  {Korotkov}}, \bibinfo {author} {\bibfnamefont {I.~L.}\ \bibnamefont
  {Chuang}},\ and\ \bibinfo {author} {\bibfnamefont {A.~G.}\ \bibnamefont
  {Petukhov}},\ }\bibfield  {title} {\enquote {\bibinfo {title} {Learning noise
  via dynamical decoupling of entangled qubits},}\ }\href@noop {} {\bibfield
  {journal} {\bibinfo  {journal} {Phys. Rev. A}\ }\textbf {\bibinfo {volume}
  {107}},\ \bibinfo {pages} {052610} (\bibinfo {year} {2023})}\BibitemShut
  {NoStop}%
\bibitem [{\citenamefont {Wu}\ \emph {et~al.}(2025)\citenamefont {Wu},
  \citenamefont {Lei}, \citenamefont {Zhang}, \citenamefont {Xue},
  \citenamefont {Hu}, \citenamefont {Li}, \citenamefont {Fu}, \citenamefont
  {Chen}, \citenamefont {Lu}, \citenamefont {Deng},\ and\ \citenamefont
  {Wu}}]{wu25}%
  \BibitemOpen
  \bibfield  {author} {\bibinfo {author} {\bibfnamefont {Z.-H.}\ \bibnamefont
  {Wu}}, \bibinfo {author} {\bibfnamefont {L.-X.}\ \bibnamefont {Lei}},
  \bibinfo {author} {\bibfnamefont {X.-F.}\ \bibnamefont {Zhang}}, \bibinfo
  {author} {\bibfnamefont {S.-C.}\ \bibnamefont {Xue}}, \bibinfo {author}
  {\bibfnamefont {S.}~\bibnamefont {Hu}}, \bibinfo {author} {\bibfnamefont
  {C.}~\bibnamefont {Li}}, \bibinfo {author} {\bibfnamefont {X.}~\bibnamefont
  {Fu}}, \bibinfo {author} {\bibfnamefont {P.-X.}\ \bibnamefont {Chen}},
  \bibinfo {author} {\bibfnamefont {K.}~\bibnamefont {Lu}}, \bibinfo {author}
  {\bibfnamefont {M.-T.}\ \bibnamefont {Deng}},\ and\ \bibinfo {author}
  {\bibfnamefont {J.-J.}\ \bibnamefont {Wu}},\ }\bibfield  {title} {\enquote
  {\bibinfo {title} {Telegraph flux noise induced beating ramsey fringe in
  transmon qubits},}\ }\href@noop {} {\bibfield  {journal} {\bibinfo  {journal}
  {Chinese Phys. Lett.}\ }\textbf {\bibinfo {volume} {42}},\ \bibinfo {pages}
  {040501} (\bibinfo {year} {2025})}\BibitemShut {NoStop}%
\bibitem [{\citenamefont {Norris}, \citenamefont {Paz-Silva},\ and\
  \citenamefont {Viola}(2016)}]{norris16}%
  \BibitemOpen
  \bibfield  {author} {\bibinfo {author} {\bibfnamefont {L.~M.}\ \bibnamefont
  {Norris}}, \bibinfo {author} {\bibfnamefont {G.~A.}\ \bibnamefont
  {Paz-Silva}},\ and\ \bibinfo {author} {\bibfnamefont {L.}~\bibnamefont
  {Viola}},\ }\bibfield  {title} {\enquote {\bibinfo {title} {Qubit noise
  spectroscopy for non-{G}aussian dephasing environments},}\ }\href@noop {}
  {\bibfield  {journal} {\bibinfo  {journal} {Phys. Rev. Lett.}\ }\textbf
  {\bibinfo {volume} {116}},\ \bibinfo {pages} {150503} (\bibinfo {year}
  {2016})}\BibitemShut {NoStop}%
\bibitem [{\citenamefont {Sung}\ \emph {et~al.}(2019)\citenamefont {Sung},
  \citenamefont {Beaudoin}, \citenamefont {Norris}, \citenamefont {Yan},
  \citenamefont {Kim}, \citenamefont {Qiu}, \citenamefont {von Lüpke},
  \citenamefont {Yoder}, \citenamefont {Orlando}, \citenamefont {Gustavsson},
  \citenamefont {Viola},\ and\ \citenamefont {Oliver}}]{sung19}%
  \BibitemOpen
  \bibfield  {author} {\bibinfo {author} {\bibfnamefont {Y.}~\bibnamefont
  {Sung}}, \bibinfo {author} {\bibfnamefont {F.}~\bibnamefont {Beaudoin}},
  \bibinfo {author} {\bibfnamefont {L.~M.}\ \bibnamefont {Norris}}, \bibinfo
  {author} {\bibfnamefont {F.}~\bibnamefont {Yan}}, \bibinfo {author}
  {\bibfnamefont {D.~K.}\ \bibnamefont {Kim}}, \bibinfo {author} {\bibfnamefont
  {J.~Y.}\ \bibnamefont {Qiu}}, \bibinfo {author} {\bibfnamefont
  {U.}~\bibnamefont {von Lüpke}}, \bibinfo {author} {\bibfnamefont {J.~L.}\
  \bibnamefont {Yoder}}, \bibinfo {author} {\bibfnamefont {T.~P.}\ \bibnamefont
  {Orlando}}, \bibinfo {author} {\bibfnamefont {S.}~\bibnamefont {Gustavsson}},
  \bibinfo {author} {\bibfnamefont {L.}~\bibnamefont {Viola}},\ and\ \bibinfo
  {author} {\bibfnamefont {W.~D.}\ \bibnamefont {Oliver}},\ }\bibfield  {title}
  {\enquote {\bibinfo {title} {Non-gaussian noise spectroscopy with a
  superconducting qubit sensor},}\ }\href@noop {} {\bibfield  {journal}
  {\bibinfo  {journal} {Nat. Commun.}\ }\textbf {\bibinfo {volume} {10}},\
  \bibinfo {pages} {3715} (\bibinfo {year} {2019})}\BibitemShut {NoStop}%
\bibitem [{\citenamefont {Ramon}(2019)}]{ramon19}%
  \BibitemOpen
  \bibfield  {author} {\bibinfo {author} {\bibfnamefont {G.}~\bibnamefont
  {Ramon}},\ }\bibfield  {title} {\enquote {\bibinfo {title} {Trispectrum
  reconstruction of non-gaussian noise},}\ }\href@noop {} {\bibfield  {journal}
  {\bibinfo  {journal} {Phys. Rev. B}\ }\textbf {\bibinfo {volume} {100}},\
  \bibinfo {pages} {161302(R)} (\bibinfo {year} {2019})}\BibitemShut {NoStop}%
\bibitem [{\citenamefont {Wudarski}\ \emph {et~al.}(2023)\citenamefont
  {Wudarski}, \citenamefont {Zhang}, \citenamefont {Korotkov}, \citenamefont
  {Petukhov},\ and\ \citenamefont {Dykman}}]{wudarski23}%
  \BibitemOpen
  \bibfield  {author} {\bibinfo {author} {\bibfnamefont {F.}~\bibnamefont
  {Wudarski}}, \bibinfo {author} {\bibfnamefont {Y.}~\bibnamefont {Zhang}},
  \bibinfo {author} {\bibfnamefont {A.~N.}\ \bibnamefont {Korotkov}}, \bibinfo
  {author} {\bibfnamefont {A.}~\bibnamefont {Petukhov}},\ and\ \bibinfo
  {author} {\bibfnamefont {M.}~\bibnamefont {Dykman}},\ }\bibfield  {title}
  {\enquote {\bibinfo {title} {Characterizing low-frequency qubit noise},}\
  }\href@noop {} {\bibfield  {journal} {\bibinfo  {journal} {Phys. Rev. Appl.}\
  }\textbf {\bibinfo {volume} {19}},\ \bibinfo {pages} {064066} (\bibinfo
  {year} {2023})}\BibitemShut {NoStop}%
\bibitem [{\citenamefont {Müller}, \citenamefont {Cole},\ and\ \citenamefont
  {Lisenfeld}(2019)}]{muller19}%
  \BibitemOpen
  \bibfield  {author} {\bibinfo {author} {\bibfnamefont {C.}~\bibnamefont
  {Müller}}, \bibinfo {author} {\bibfnamefont {J.~H.}\ \bibnamefont {Cole}},\
  and\ \bibinfo {author} {\bibfnamefont {J.}~\bibnamefont {Lisenfeld}},\
  }\bibfield  {title} {\enquote {\bibinfo {title} {Towards understanding
  two-level-systems in amorphous solids: insights from quantum circuits},}\
  }\href@noop {} {\bibfield  {journal} {\bibinfo  {journal} {Rep. Prog. Phys.}\
  }\textbf {\bibinfo {volume} {82}},\ \bibinfo {pages} {124501} (\bibinfo
  {year} {2019})}\BibitemShut {NoStop}%
\bibitem [{\citenamefont {Klimov}\ \emph {et~al.}(2018)\citenamefont {Klimov},
  \citenamefont {Kelly}, \citenamefont {Chen}, \citenamefont {Neeley},
  \citenamefont {Megrant}, \citenamefont {Burkett}, \citenamefont {Barends},
  \citenamefont {Arya}, \citenamefont {Chiaro}, \citenamefont {Chen},
  \citenamefont {Dunsworth}, \citenamefont {Fowler}, \citenamefont {Foxen},
  \citenamefont {Gidney}, \citenamefont {Giustina}, \citenamefont {Graff},
  \citenamefont {Huang}, \citenamefont {Jeffrey}, \citenamefont {Lucero},
  \citenamefont {Mutus}, \citenamefont {Naaman}, \citenamefont {Neill},
  \citenamefont {Quintana}, \citenamefont {Roushan}, \citenamefont {Sank},
  \citenamefont {Vainsencher}, \citenamefont {Wenner}, \citenamefont {White},
  \citenamefont {Boixo}, \citenamefont {Babbush}, \citenamefont {Smelyanskiy},
  \citenamefont {Neven},\ and\ \citenamefont {Martinis}}]{klimov18}%
  \BibitemOpen
  \bibfield  {author} {\bibinfo {author} {\bibfnamefont {P.~V.}\ \bibnamefont
  {Klimov}}, \bibinfo {author} {\bibfnamefont {J.}~\bibnamefont {Kelly}},
  \bibinfo {author} {\bibfnamefont {Z.}~\bibnamefont {Chen}}, \bibinfo {author}
  {\bibfnamefont {M.}~\bibnamefont {Neeley}}, \bibinfo {author} {\bibfnamefont
  {A.}~\bibnamefont {Megrant}}, \bibinfo {author} {\bibfnamefont
  {B.}~\bibnamefont {Burkett}}, \bibinfo {author} {\bibfnamefont
  {R.}~\bibnamefont {Barends}}, \bibinfo {author} {\bibfnamefont
  {K.}~\bibnamefont {Arya}}, \bibinfo {author} {\bibfnamefont {B.}~\bibnamefont
  {Chiaro}}, \bibinfo {author} {\bibfnamefont {Y.}~\bibnamefont {Chen}},
  \bibinfo {author} {\bibfnamefont {A.}~\bibnamefont {Dunsworth}}, \bibinfo
  {author} {\bibfnamefont {A.}~\bibnamefont {Fowler}}, \bibinfo {author}
  {\bibfnamefont {B.}~\bibnamefont {Foxen}}, \bibinfo {author} {\bibfnamefont
  {C.}~\bibnamefont {Gidney}}, \bibinfo {author} {\bibfnamefont
  {M.}~\bibnamefont {Giustina}}, \bibinfo {author} {\bibfnamefont
  {R.}~\bibnamefont {Graff}}, \bibinfo {author} {\bibfnamefont
  {T.}~\bibnamefont {Huang}}, \bibinfo {author} {\bibfnamefont
  {E.}~\bibnamefont {Jeffrey}}, \bibinfo {author} {\bibfnamefont
  {E.}~\bibnamefont {Lucero}}, \bibinfo {author} {\bibfnamefont {J.~Y.}\
  \bibnamefont {Mutus}}, \bibinfo {author} {\bibfnamefont {O.}~\bibnamefont
  {Naaman}}, \bibinfo {author} {\bibfnamefont {C.}~\bibnamefont {Neill}},
  \bibinfo {author} {\bibfnamefont {C.}~\bibnamefont {Quintana}}, \bibinfo
  {author} {\bibfnamefont {P.}~\bibnamefont {Roushan}}, \bibinfo {author}
  {\bibfnamefont {D.}~\bibnamefont {Sank}}, \bibinfo {author} {\bibfnamefont
  {A.}~\bibnamefont {Vainsencher}}, \bibinfo {author} {\bibfnamefont
  {J.}~\bibnamefont {Wenner}}, \bibinfo {author} {\bibfnamefont {T.~C.}\
  \bibnamefont {White}}, \bibinfo {author} {\bibfnamefont {S.}~\bibnamefont
  {Boixo}}, \bibinfo {author} {\bibfnamefont {R.}~\bibnamefont {Babbush}},
  \bibinfo {author} {\bibfnamefont {V.~N.}\ \bibnamefont {Smelyanskiy}},
  \bibinfo {author} {\bibfnamefont {H.}~\bibnamefont {Neven}},\ and\ \bibinfo
  {author} {\bibfnamefont {J.~M.}\ \bibnamefont {Martinis}},\ }\bibfield
  {title} {\enquote {\bibinfo {title} {Fluctuations of energy-relaxation times
  in superconducting qubits},}\ }\href@noop {} {\bibfield  {journal} {\bibinfo
  {journal} {Phys. Rev. Lett.}\ }\textbf {\bibinfo {volume} {121}},\ \bibinfo
  {pages} {090502} (\bibinfo {year} {2018})}\BibitemShut {NoStop}%
\bibitem [{\citenamefont {Bergli}, \citenamefont {Galperin},\ and\
  \citenamefont {Altshuler}(2009)}]{bergli09}%
  \BibitemOpen
  \bibfield  {author} {\bibinfo {author} {\bibfnamefont {J.}~\bibnamefont
  {Bergli}}, \bibinfo {author} {\bibfnamefont {Y.~M.}\ \bibnamefont
  {Galperin}},\ and\ \bibinfo {author} {\bibfnamefont {B.~L.}\ \bibnamefont
  {Altshuler}},\ }\bibfield  {title} {\enquote {\bibinfo {title} {Decoherence
  in qubits due to low-frequency noise},}\ }\href@noop {} {\bibfield  {journal}
  {\bibinfo  {journal} {New J. Phys.}\ }\textbf {\bibinfo {volume} {11}},\
  \bibinfo {pages} {025002} (\bibinfo {year} {2009})}\BibitemShut {NoStop}%
\bibitem [{\citenamefont {Cywi\ifmmode~\acute{n}\else \'{n}\fi{}ski}\ \emph
  {et~al.}(2008)\citenamefont {Cywi\ifmmode~\acute{n}\else \'{n}\fi{}ski},
  \citenamefont {Lutchyn}, \citenamefont {Nave},\ and\ \citenamefont
  {Das~Sarma}}]{cywinski08}%
  \BibitemOpen
  \bibfield  {author} {\bibinfo {author} {\bibfnamefont {L.}~\bibnamefont
  {Cywi\ifmmode~\acute{n}\else \'{n}\fi{}ski}}, \bibinfo {author}
  {\bibfnamefont {R.~M.}\ \bibnamefont {Lutchyn}}, \bibinfo {author}
  {\bibfnamefont {C.~P.}\ \bibnamefont {Nave}},\ and\ \bibinfo {author}
  {\bibfnamefont {S.}~\bibnamefont {Das~Sarma}},\ }\bibfield  {title} {\enquote
  {\bibinfo {title} {How to enhance dephasing time in superconducting
  qubits},}\ }\href@noop {} {\bibfield  {journal} {\bibinfo  {journal} {Phys.
  Rev. B}\ }\textbf {\bibinfo {volume} {77}},\ \bibinfo {pages} {174509}
  (\bibinfo {year} {2008})}\BibitemShut {NoStop}%
\bibitem [{\citenamefont {Chen}, \citenamefont {Zhang},\ and\ \citenamefont
  {Shi}(2026)}]{chen26}%
  \BibitemOpen
  \bibfield  {author} {\bibinfo {author} {\bibfnamefont {Y.}~\bibnamefont
  {Chen}}, \bibinfo {author} {\bibfnamefont {S.}~\bibnamefont {Zhang}},\ and\
  \bibinfo {author} {\bibfnamefont {Q.}~\bibnamefont {Shi}},\ }\bibfield
  {title} {\enquote {\bibinfo {title} {Simulation of one and two qubit
  superconducting quantum gates in the presence of non-markovian $1/f$
  noise},}\ }\href@noop {} {\bibfield  {journal} {\bibinfo  {journal} {Phys.
  Rev. B}\ }\textbf {\bibinfo {volume} {113}},\ \bibinfo {pages} {094302}
  (\bibinfo {year} {2026})}\BibitemShut {NoStop}%
\bibitem [{\citenamefont {Knill}, \citenamefont {Laflamme},\ and\ \citenamefont
  {Viola}(2000)}]{knill00}%
  \BibitemOpen
  \bibfield  {author} {\bibinfo {author} {\bibfnamefont {E.}~\bibnamefont
  {Knill}}, \bibinfo {author} {\bibfnamefont {R.}~\bibnamefont {Laflamme}},\
  and\ \bibinfo {author} {\bibfnamefont {L.}~\bibnamefont {Viola}},\ }\bibfield
   {title} {\enquote {\bibinfo {title} {Theory of quantum error correction for
  general noise},}\ }\href@noop {} {\bibfield  {journal} {\bibinfo  {journal}
  {Phys.~Rev.~Lett.}\ }\textbf {\bibinfo {volume} {84}},\ \bibinfo {pages}
  {2525--2528} (\bibinfo {year} {2000})}\BibitemShut {NoStop}%
\bibitem [{\citenamefont {Figueroa-Romero}, \citenamefont {Modi},\ and\
  \citenamefont {Hsieh}(2022)}]{figueroa22}%
  \BibitemOpen
  \bibfield  {author} {\bibinfo {author} {\bibfnamefont {P.}~\bibnamefont
  {Figueroa-Romero}}, \bibinfo {author} {\bibfnamefont {K.}~\bibnamefont
  {Modi}},\ and\ \bibinfo {author} {\bibfnamefont {M.-H.}\ \bibnamefont
  {Hsieh}},\ }\bibfield  {title} {\enquote {\bibinfo {title} {Towards a general
  framework of randomized benchmarking incorporating non-markovian noise},}\
  }\href {https://doi.org/10.22331/q-2022-12-01-868} {\bibfield  {journal}
  {\bibinfo  {journal} {Quantum}\ }\textbf {\bibinfo {volume} {6}},\ \bibinfo
  {pages} {868} (\bibinfo {year} {2022})}\BibitemShut {NoStop}%
\bibitem [{\citenamefont {Arute}\ \emph {et~al.}(2019)\citenamefont {Arute},
  \citenamefont {Arya}, \citenamefont {Babbush}, \citenamefont {Bacon},
  \citenamefont {Bardin}, \citenamefont {Barends}, \citenamefont {Biswas},
  \citenamefont {Boixo}, \citenamefont {Brandao}, \citenamefont {Buell} \emph
  {et~al.}}]{arute19}%
  \BibitemOpen
  \bibfield  {author} {\bibinfo {author} {\bibfnamefont {F.}~\bibnamefont
  {Arute}}, \bibinfo {author} {\bibfnamefont {K.}~\bibnamefont {Arya}},
  \bibinfo {author} {\bibfnamefont {R.}~\bibnamefont {Babbush}}, \bibinfo
  {author} {\bibfnamefont {D.}~\bibnamefont {Bacon}}, \bibinfo {author}
  {\bibfnamefont {J.~C.}\ \bibnamefont {Bardin}}, \bibinfo {author}
  {\bibfnamefont {R.}~\bibnamefont {Barends}}, \bibinfo {author} {\bibfnamefont
  {R.}~\bibnamefont {Biswas}}, \bibinfo {author} {\bibfnamefont
  {S.}~\bibnamefont {Boixo}}, \bibinfo {author} {\bibfnamefont {F.~G.}\
  \bibnamefont {Brandao}}, \bibinfo {author} {\bibfnamefont {D.~A.}\
  \bibnamefont {Buell}}, \emph {et~al.},\ }\bibfield  {title} {\enquote
  {\bibinfo {title} {Quantum supremacy using a programmable superconducting
  processor},}\ }\href@noop {} {\bibfield  {journal} {\bibinfo  {journal}
  {Nature}\ }\textbf {\bibinfo {volume} {574}},\ \bibinfo {pages} {505--510}
  (\bibinfo {year} {2019})}\BibitemShut {NoStop}%
\bibitem [{\citenamefont {Morvan}\ \emph {et~al.}(2024)\citenamefont {Morvan}
  \emph {et~al.}}]{morvan24}%
  \BibitemOpen
  \bibfield  {author} {\bibinfo {author} {\bibfnamefont {A.}~\bibnamefont
  {Morvan}} \emph {et~al.},\ }\bibfield  {title} {\enquote {\bibinfo {title}
  {Phase transitions in random circuit sampling},}\ }\href
  {https://doi.org/10.1038/s41586-024-07998-6} {\bibfield  {journal} {\bibinfo
  {journal} {Nature}\ }\textbf {\bibinfo {volume} {634}},\ \bibinfo {pages}
  {328--333} (\bibinfo {year} {2024})}\BibitemShut {NoStop}%
\bibitem [{\citenamefont {Wallman}\ and\ \citenamefont
  {Emerson}(2016)}]{wallman16}%
  \BibitemOpen
  \bibfield  {author} {\bibinfo {author} {\bibfnamefont {J.~J.}\ \bibnamefont
  {Wallman}}\ and\ \bibinfo {author} {\bibfnamefont {J.}~\bibnamefont
  {Emerson}},\ }\bibfield  {title} {\enquote {\bibinfo {title} {Noise tailoring
  for scalable quantum computation via randomized compiling},}\ }\href
  {https://doi.org/10.1103/PhysRevA.94.052325} {\bibfield  {journal} {\bibinfo
  {journal} {Phys. Rev. A}\ }\textbf {\bibinfo {volume} {94}},\ \bibinfo
  {pages} {052325} (\bibinfo {year} {2016})}\BibitemShut {NoStop}%
\bibitem [{\citenamefont {Hashim}\ \emph {et~al.}(2021)\citenamefont {Hashim},
  \citenamefont {Naik}, \citenamefont {Morvan}, \citenamefont {Ville},
  \citenamefont {Mitchell}, \citenamefont {Kreikebaum}, \citenamefont {Davis},
  \citenamefont {Smith}, \citenamefont {Iancu}, \citenamefont {O'Brien},
  \citenamefont {Hincks}, \citenamefont {Wallman}, \citenamefont {Emerson},\
  and\ \citenamefont {Siddiqi}}]{hashim21}%
  \BibitemOpen
  \bibfield  {author} {\bibinfo {author} {\bibfnamefont {A.}~\bibnamefont
  {Hashim}}, \bibinfo {author} {\bibfnamefont {R.~K.}\ \bibnamefont {Naik}},
  \bibinfo {author} {\bibfnamefont {A.}~\bibnamefont {Morvan}}, \bibinfo
  {author} {\bibfnamefont {J.-L.}\ \bibnamefont {Ville}}, \bibinfo {author}
  {\bibfnamefont {B.}~\bibnamefont {Mitchell}}, \bibinfo {author}
  {\bibfnamefont {J.~M.}\ \bibnamefont {Kreikebaum}}, \bibinfo {author}
  {\bibfnamefont {M.}~\bibnamefont {Davis}}, \bibinfo {author} {\bibfnamefont
  {E.}~\bibnamefont {Smith}}, \bibinfo {author} {\bibfnamefont
  {C.}~\bibnamefont {Iancu}}, \bibinfo {author} {\bibfnamefont {K.~P.}\
  \bibnamefont {O'Brien}}, \bibinfo {author} {\bibfnamefont {I.}~\bibnamefont
  {Hincks}}, \bibinfo {author} {\bibfnamefont {J.~J.}\ \bibnamefont {Wallman}},
  \bibinfo {author} {\bibfnamefont {J.}~\bibnamefont {Emerson}},\ and\ \bibinfo
  {author} {\bibfnamefont {I.}~\bibnamefont {Siddiqi}},\ }\bibfield  {title}
  {\enquote {\bibinfo {title} {Randomized compiling for scalable quantum
  computing on a noisy superconducting quantum processor},}\ }\href
  {https://doi.org/10.1103/PhysRevX.11.041039} {\bibfield  {journal} {\bibinfo
  {journal} {Phys. Rev. X}\ }\textbf {\bibinfo {volume} {11}},\ \bibinfo
  {pages} {041039} (\bibinfo {year} {2021})}\BibitemShut {NoStop}%
\bibitem [{\citenamefont {Winick}\ \emph {et~al.}(2022)\citenamefont {Winick},
  \citenamefont {Wallman}, \citenamefont {Dahlen}, \citenamefont {Hincks},
  \citenamefont {Ospadov},\ and\ \citenamefont {Emerson}}]{winick22}%
  \BibitemOpen
  \bibfield  {author} {\bibinfo {author} {\bibfnamefont {A.}~\bibnamefont
  {Winick}}, \bibinfo {author} {\bibfnamefont {J.~J.}\ \bibnamefont {Wallman}},
  \bibinfo {author} {\bibfnamefont {D.}~\bibnamefont {Dahlen}}, \bibinfo
  {author} {\bibfnamefont {I.}~\bibnamefont {Hincks}}, \bibinfo {author}
  {\bibfnamefont {E.}~\bibnamefont {Ospadov}},\ and\ \bibinfo {author}
  {\bibfnamefont {J.}~\bibnamefont {Emerson}},\ }\href@noop {} {\enquote
  {\bibinfo {title} {Concepts and conditions for error suppression through
  randomized compiling},}\ } (\bibinfo {year} {2022}),\ \Eprint
  {https://arxiv.org/abs/2212.07500} {arXiv:2212.07500 [quant-ph]} \BibitemShut
  {NoStop}%
\bibitem [{\citenamefont {Groszkowski}\ \emph {et~al.}(2023)\citenamefont
  {Groszkowski}, \citenamefont {Seif}, \citenamefont {Koch},\ and\
  \citenamefont {Clerk}}]{groszkowski23}%
  \BibitemOpen
  \bibfield  {author} {\bibinfo {author} {\bibfnamefont {P.}~\bibnamefont
  {Groszkowski}}, \bibinfo {author} {\bibfnamefont {A.}~\bibnamefont {Seif}},
  \bibinfo {author} {\bibfnamefont {J.}~\bibnamefont {Koch}},\ and\ \bibinfo
  {author} {\bibfnamefont {A.~A.}\ \bibnamefont {Clerk}},\ }\bibfield  {title}
  {\enquote {\bibinfo {title} {Simple master equations for describing driven
  systems subject to classical non-markovian noise},}\ }\href@noop {}
  {\bibfield  {journal} {\bibinfo  {journal} {Quantum}\ }\textbf {\bibinfo
  {volume} {7}},\ \bibinfo {pages} {972} (\bibinfo {year} {2023})},\ \Eprint
  {https://arxiv.org/abs/2207.03980} {2207.03980} \BibitemShut {NoStop}%
\bibitem [{\citenamefont {Gul{\'a}csi}\ and\ \citenamefont
  {Burkard}(2025)}]{gulacsi25}%
  \BibitemOpen
  \bibfield  {author} {\bibinfo {author} {\bibfnamefont {B.}~\bibnamefont
  {Gul{\'a}csi}}\ and\ \bibinfo {author} {\bibfnamefont {G.}~\bibnamefont
  {Burkard}},\ }\bibfield  {title} {\enquote {\bibinfo {title} {Temporally
  correlated quantum noise in driven quantum systems with applications to
  quantum gate operations},}\ }\href@noop {} {\bibfield  {journal} {\bibinfo
  {journal} {Phys. Rev. Research}\ }\textbf {\bibinfo {volume} {7}},\ \bibinfo
  {pages} {023073} (\bibinfo {year} {2025})}\BibitemShut {NoStop}%
\bibitem [{\citenamefont {Brillant}\ \emph {et~al.}(2025)\citenamefont
  {Brillant}, \citenamefont {Groszkowski}, \citenamefont {Seif}, \citenamefont
  {Koch},\ and\ \citenamefont {Clerk}}]{brillant25}%
  \BibitemOpen
  \bibfield  {author} {\bibinfo {author} {\bibfnamefont {A.}~\bibnamefont
  {Brillant}}, \bibinfo {author} {\bibfnamefont {P.}~\bibnamefont
  {Groszkowski}}, \bibinfo {author} {\bibfnamefont {A.}~\bibnamefont {Seif}},
  \bibinfo {author} {\bibfnamefont {J.}~\bibnamefont {Koch}},\ and\ \bibinfo
  {author} {\bibfnamefont {A.~A.}\ \bibnamefont {Clerk}},\ }\bibfield  {title}
  {\enquote {\bibinfo {title} {Randomized benchmarking with non-markovian noise
  and realistic finite-time gates},}\ }\href
  {https://doi.org/10.1103/tmfd-qc5q} {\bibfield  {journal} {\bibinfo
  {journal} {Phys. Rev. Lett.}\ }\textbf {\bibinfo {volume} {135}},\ \bibinfo
  {pages} {070601} (\bibinfo {year} {2025})}\BibitemShut {NoStop}%
\bibitem [{\citenamefont {Tanimura}(2006)}]{tanimura06}%
  \BibitemOpen
  \bibfield  {author} {\bibinfo {author} {\bibfnamefont {Y.}~\bibnamefont
  {Tanimura}},\ }\bibfield  {title} {\enquote {\bibinfo {title} {Stochastic
  liouville, langevin, fokker–planck, and master equation approaches to
  quantum dissipative systems},}\ }\href
  {https://doi.org/10.1143/JPSJ.75.082001} {\bibfield  {journal} {\bibinfo
  {journal} {J. Phys. Soc. Jpn.}\ }\textbf {\bibinfo {volume} {75}},\ \bibinfo
  {pages} {082001} (\bibinfo {year} {2006})}\BibitemShut {NoStop}%
\bibitem [{\citenamefont {Shi}\ \emph {et~al.}(2009)\citenamefont {Shi},
  \citenamefont {Chen}, \citenamefont {Nan}, \citenamefont {Xu},\ and\
  \citenamefont {Yan}}]{shi09c}%
  \BibitemOpen
  \bibfield  {author} {\bibinfo {author} {\bibfnamefont {Q.}~\bibnamefont
  {Shi}}, \bibinfo {author} {\bibfnamefont {L.-P.}\ \bibnamefont {Chen}},
  \bibinfo {author} {\bibfnamefont {G.-J.}\ \bibnamefont {Nan}}, \bibinfo
  {author} {\bibfnamefont {R.-X.}\ \bibnamefont {Xu}},\ and\ \bibinfo {author}
  {\bibfnamefont {Y.-J.}\ \bibnamefont {Yan}},\ }\bibfield  {title} {\enquote
  {\bibinfo {title} {Electron transfer dynamics: Zusman equation versus exact
  theory},}\ }\href@noop {} {\bibfield  {journal} {\bibinfo  {journal} {J.
  Chem. Phys.}\ }\textbf {\bibinfo {volume} {130}},\ \bibinfo {pages} {164518}
  (\bibinfo {year} {2009})}\BibitemShut {NoStop}%
\bibitem [{\citenamefont {Shi}\ \emph {et~al.}(2018)\citenamefont {Shi},
  \citenamefont {Xu}, \citenamefont {Yan},\ and\ \citenamefont {Xu}}]{shi18}%
  \BibitemOpen
  \bibfield  {author} {\bibinfo {author} {\bibfnamefont {Q.}~\bibnamefont
  {Shi}}, \bibinfo {author} {\bibfnamefont {Y.}~\bibnamefont {Xu}}, \bibinfo
  {author} {\bibfnamefont {Y.}~\bibnamefont {Yan}},\ and\ \bibinfo {author}
  {\bibfnamefont {M.}~\bibnamefont {Xu}},\ }\bibfield  {title} {\enquote
  {\bibinfo {title} {Efficient propagation of the hierarchical equations of
  motion using the matrix product state method},}\ }\href
  {https://doi.org/10.1063/1.5026753} {\bibfield  {journal} {\bibinfo
  {journal} {J.~Chem.~Phys.}\ }\textbf {\bibinfo {volume} {148}},\ \bibinfo
  {pages} {174102} (\bibinfo {year} {2018})}\BibitemShut {NoStop}%
\bibitem [{\citenamefont {Sarovar}\ and\ \citenamefont
  {Grace}(2012)}]{sarovar12}%
  \BibitemOpen
  \bibfield  {author} {\bibinfo {author} {\bibfnamefont {M.}~\bibnamefont
  {Sarovar}}\ and\ \bibinfo {author} {\bibfnamefont {M.~D.}\ \bibnamefont
  {Grace}},\ }\bibfield  {title} {\enquote {\bibinfo {title} {Reduced equations
  of motion for quantum systems driven by diffusive markov processes},}\ }\href
  {https://doi.org/10.1103/PhysRevLett.109.130401} {\bibfield  {journal}
  {\bibinfo  {journal} {Phys. Rev. Lett.}\ }\textbf {\bibinfo {volume} {109}},\
  \bibinfo {pages} {130401} (\bibinfo {year} {2012})}\BibitemShut {NoStop}%
\bibitem [{\citenamefont {Shapiro}\ and\ \citenamefont
  {Loginov}(1978)}]{shapiro78}%
  \BibitemOpen
  \bibfield  {author} {\bibinfo {author} {\bibfnamefont {V.}~\bibnamefont
  {Shapiro}}\ and\ \bibinfo {author} {\bibfnamefont {V.}~\bibnamefont
  {Loginov}},\ }\bibfield  {title} {\enquote {\bibinfo {title} {Formulae of
  differentiation” and their use for solving stochastic equations},}\
  }\href@noop {} {\bibfield  {journal} {\bibinfo  {journal} {Phys.~A}\ }\textbf
  {\bibinfo {volume} {91}},\ \bibinfo {pages} {563--574} (\bibinfo {year}
  {1978})}\BibitemShut {NoStop}%
\bibitem [{\citenamefont {Saira}\ \emph {et~al.}(2007)\citenamefont {Saira},
  \citenamefont {Bergholm}, \citenamefont {Ojanen},\ and\ \citenamefont
  {M{\"o}tt{\"o}nen}}]{saira07a}%
  \BibitemOpen
  \bibfield  {author} {\bibinfo {author} {\bibfnamefont {O.-P.}\ \bibnamefont
  {Saira}}, \bibinfo {author} {\bibfnamefont {V.}~\bibnamefont {Bergholm}},
  \bibinfo {author} {\bibfnamefont {T.}~\bibnamefont {Ojanen}},\ and\ \bibinfo
  {author} {\bibfnamefont {M.}~\bibnamefont {M{\"o}tt{\"o}nen}},\ }\bibfield
  {title} {\enquote {\bibinfo {title} {Equivalent qubit dynamics under
  classical and quantum noise},}\ }\href@noop {} {\bibfield  {journal}
  {\bibinfo  {journal} {Phys. Rev. A}\ }\textbf {\bibinfo {volume} {75}},\
  \bibinfo {pages} {012308} (\bibinfo {year} {2007})}\BibitemShut {NoStop}%
\bibitem [{\citenamefont {Chen}\ and\ \citenamefont {Silbey}(2011)}]{chen11b}%
  \BibitemOpen
  \bibfield  {author} {\bibinfo {author} {\bibfnamefont {X.}~\bibnamefont
  {Chen}}\ and\ \bibinfo {author} {\bibfnamefont {R.~J.}\ \bibnamefont
  {Silbey}},\ }\bibfield  {title} {\enquote {\bibinfo {title} {Excitation
  energy transfer in a non-markovian dynamical disordered environment:
  Localization, narrowing, and transfer efficiency},}\ }\href@noop {}
  {\bibfield  {journal} {\bibinfo  {journal} {J.~Phys.~Chem.~B}\ }\textbf
  {\bibinfo {volume} {115}},\ \bibinfo {pages} {5499--5509} (\bibinfo {year}
  {2011})}\BibitemShut {NoStop}%
\bibitem [{\citenamefont {Zwanzig}(2001)}]{zwanzig01}%
  \BibitemOpen
  \bibfield  {author} {\bibinfo {author} {\bibfnamefont {R.}~\bibnamefont
  {Zwanzig}},\ }\href@noop {} {\emph {\bibinfo {title} {Nonequilibrium
  Statistical Mechanics}}}\ (\bibinfo  {publisher} {Oxford},\ \bibinfo
  {address} {New York},\ \bibinfo {year} {2001})\BibitemShut {NoStop}%
\bibitem [{\citenamefont {Guan}\ \emph {et~al.}(2024)\citenamefont {Guan},
  \citenamefont {Bao}, \citenamefont {Peng}, \citenamefont {Lan},\ and\
  \citenamefont {Shi}}]{guan24}%
  \BibitemOpen
  \bibfield  {author} {\bibinfo {author} {\bibfnamefont {W.}~\bibnamefont
  {Guan}}, \bibinfo {author} {\bibfnamefont {P.}~\bibnamefont {Bao}}, \bibinfo
  {author} {\bibfnamefont {J.}~\bibnamefont {Peng}}, \bibinfo {author}
  {\bibfnamefont {Z.}~\bibnamefont {Lan}},\ and\ \bibinfo {author}
  {\bibfnamefont {Q.}~\bibnamefont {Shi}},\ }\bibfield  {title} {\enquote
  {\bibinfo {title} {mpsqd: A matrix product state based python package to
  simulate closed and open system quantum dynamics},}\ }\href
  {https://doi.org/10.1063/5.0226214} {\bibfield  {journal} {\bibinfo
  {journal} {J.~Chem.~Phys.}\ }\textbf {\bibinfo {volume} {161}},\ \bibinfo
  {pages} {122501} (\bibinfo {year} {2024})}\BibitemShut {NoStop}%
\bibitem [{\citenamefont {Lubich}, \citenamefont {Oseledets},\ and\
  \citenamefont {Vandereycken}(2015)}]{lubich15}%
  \BibitemOpen
  \bibfield  {author} {\bibinfo {author} {\bibfnamefont {C.}~\bibnamefont
  {Lubich}}, \bibinfo {author} {\bibfnamefont {I.}~\bibnamefont {Oseledets}},\
  and\ \bibinfo {author} {\bibfnamefont {B.}~\bibnamefont {Vandereycken}},\
  }\bibfield  {title} {\enquote {\bibinfo {title} {Time integration of tensor
  trains},}\ }\href@noop {} {\bibfield  {journal} {\bibinfo  {journal} {SIAM J.
  Numer. Anal.}\ }\textbf {\bibinfo {volume} {53}},\ \bibinfo {pages}
  {917--941} (\bibinfo {year} {2015})}\BibitemShut {NoStop}%
\bibitem [{\citenamefont {Horodecki}, \citenamefont {Horodecki},\ and\
  \citenamefont {Horodecki}(1999)}]{horodecki99}%
  \BibitemOpen
  \bibfield  {author} {\bibinfo {author} {\bibfnamefont {M.}~\bibnamefont
  {Horodecki}}, \bibinfo {author} {\bibfnamefont {P.}~\bibnamefont
  {Horodecki}},\ and\ \bibinfo {author} {\bibfnamefont {R.}~\bibnamefont
  {Horodecki}},\ }\bibfield  {title} {\enquote {\bibinfo {title} {General
  teleportation channel, singlet fraction, and quasidistillation},}\ }\href
  {https://doi.org/10.1103/PhysRevA.60.1888} {\bibfield  {journal} {\bibinfo
  {journal} {Phys. Rev. A}\ }\textbf {\bibinfo {volume} {60}},\ \bibinfo
  {pages} {1888--1898} (\bibinfo {year} {1999})}\BibitemShut {NoStop}%
\bibitem [{\citenamefont {Nielsen}(2002)}]{nielsen02avg}%
  \BibitemOpen
  \bibfield  {author} {\bibinfo {author} {\bibfnamefont {M.~A.}\ \bibnamefont
  {Nielsen}},\ }\bibfield  {title} {\enquote {\bibinfo {title} {A simple
  formula for the average gate fidelity of a quantum dynamical operation},}\
  }\href {https://doi.org/10.1016/S0375-9601(02)01272-0} {\bibfield  {journal}
  {\bibinfo  {journal} {Phys. Lett. A}\ }\textbf {\bibinfo {volume} {303}},\
  \bibinfo {pages} {249--252} (\bibinfo {year} {2002})}\BibitemShut {NoStop}%
\bibitem [{\citenamefont {McKay}\ \emph {et~al.}(2017)\citenamefont {McKay},
  \citenamefont {Wood}, \citenamefont {Sheldon}, \citenamefont {Chow},\ and\
  \citenamefont {Gambetta}}]{mckay17}%
  \BibitemOpen
  \bibfield  {author} {\bibinfo {author} {\bibfnamefont {D.~C.}\ \bibnamefont
  {McKay}}, \bibinfo {author} {\bibfnamefont {C.~J.}\ \bibnamefont {Wood}},
  \bibinfo {author} {\bibfnamefont {S.}~\bibnamefont {Sheldon}}, \bibinfo
  {author} {\bibfnamefont {J.~M.}\ \bibnamefont {Chow}},\ and\ \bibinfo
  {author} {\bibfnamefont {J.~M.}\ \bibnamefont {Gambetta}},\ }\bibfield
  {title} {\enquote {\bibinfo {title} {Efficient {$Z$} gates for quantum
  computing},}\ }\href {https://doi.org/10.1103/PhysRevA.96.022330} {\bibfield
  {journal} {\bibinfo  {journal} {Phys. Rev. A}\ }\textbf {\bibinfo {volume}
  {96}},\ \bibinfo {pages} {022330} (\bibinfo {year} {2017})}\BibitemShut
  {NoStop}%
\bibitem [{\citenamefont {Gao}\ \emph {et~al.}(2025)\citenamefont {Gao},
  \citenamefont {Fan}, \citenamefont {Zha}, \citenamefont {Zhu}, \citenamefont
  {Pan} \emph {et~al.}}]{gao25}%
  \BibitemOpen
  \bibfield  {author} {\bibinfo {author} {\bibfnamefont {D.}~\bibnamefont
  {Gao}}, \bibinfo {author} {\bibfnamefont {D.}~\bibnamefont {Fan}}, \bibinfo
  {author} {\bibfnamefont {C.}~\bibnamefont {Zha}}, \bibinfo {author}
  {\bibfnamefont {X.}~\bibnamefont {Zhu}}, \bibinfo {author} {\bibfnamefont
  {J.-W.}\ \bibnamefont {Pan}}, \emph {et~al.},\ }\bibfield  {title} {\enquote
  {\bibinfo {title} {Establishing a new benchmark in quantum computational
  advantage with 105-qubit zuchongzhi 3.0 processor},}\ }\href@noop {}
  {\bibfield  {journal} {\bibinfo  {journal} {Phys. Rev. Lett.}\ }\textbf
  {\bibinfo {volume} {134}},\ \bibinfo {pages} {090601} (\bibinfo {year}
  {2025})}\BibitemShut {NoStop}%
\bibitem [{\citenamefont {Spiecker}\ \emph {et~al.}(2023)\citenamefont
  {Spiecker}, \citenamefont {Paluch}, \citenamefont {Gosling}, \citenamefont
  {Drucker}, \citenamefont {Matityahu}, \citenamefont {Gusenkova},
  \citenamefont {G{\"u}nzler}, \citenamefont {Rieger}, \citenamefont
  {Takmakov}, \citenamefont {Valenti}, \citenamefont {Winkel}, \citenamefont
  {Gebauer}, \citenamefont {Sander}, \citenamefont {Catelani}, \citenamefont
  {Shnirman}, \citenamefont {Ustinov}, \citenamefont {Wernsdorfer},
  \citenamefont {Cohen},\ and\ \citenamefont {Pop}}]{spiecker23}%
  \BibitemOpen
  \bibfield  {author} {\bibinfo {author} {\bibfnamefont {M.}~\bibnamefont
  {Spiecker}}, \bibinfo {author} {\bibfnamefont {P.}~\bibnamefont {Paluch}},
  \bibinfo {author} {\bibfnamefont {N.}~\bibnamefont {Gosling}}, \bibinfo
  {author} {\bibfnamefont {N.}~\bibnamefont {Drucker}}, \bibinfo {author}
  {\bibfnamefont {S.}~\bibnamefont {Matityahu}}, \bibinfo {author}
  {\bibfnamefont {D.}~\bibnamefont {Gusenkova}}, \bibinfo {author}
  {\bibfnamefont {S.}~\bibnamefont {G{\"u}nzler}}, \bibinfo {author}
  {\bibfnamefont {D.}~\bibnamefont {Rieger}}, \bibinfo {author} {\bibfnamefont
  {I.}~\bibnamefont {Takmakov}}, \bibinfo {author} {\bibfnamefont
  {F.}~\bibnamefont {Valenti}}, \bibinfo {author} {\bibfnamefont
  {P.}~\bibnamefont {Winkel}}, \bibinfo {author} {\bibfnamefont
  {R.}~\bibnamefont {Gebauer}}, \bibinfo {author} {\bibfnamefont
  {O.}~\bibnamefont {Sander}}, \bibinfo {author} {\bibfnamefont
  {G.}~\bibnamefont {Catelani}}, \bibinfo {author} {\bibfnamefont
  {A.}~\bibnamefont {Shnirman}}, \bibinfo {author} {\bibfnamefont {A.~V.}\
  \bibnamefont {Ustinov}}, \bibinfo {author} {\bibfnamefont {W.}~\bibnamefont
  {Wernsdorfer}}, \bibinfo {author} {\bibfnamefont {Y.}~\bibnamefont {Cohen}},\
  and\ \bibinfo {author} {\bibfnamefont {I.~M.}\ \bibnamefont {Pop}},\
  }\bibfield  {title} {\enquote {\bibinfo {title} {Two-level system
  hyperpolarization using a quantum {S}zilard engine},}\ }\href
  {https://doi.org/10.1038/s41567-023-02082-8} {\bibfield  {journal} {\bibinfo
  {journal} {Nat. Phys.}\ }\textbf {\bibinfo {volume} {19}},\ \bibinfo {pages}
  {1320--1325} (\bibinfo {year} {2023})}\BibitemShut {NoStop}%
\bibitem [{\citenamefont {Spiecker}\ \emph {et~al.}(2024)\citenamefont
  {Spiecker}, \citenamefont {Pavlov}, \citenamefont {Shnirman},\ and\
  \citenamefont {Pop}}]{spiecker24}%
  \BibitemOpen
  \bibfield  {author} {\bibinfo {author} {\bibfnamefont {M.}~\bibnamefont
  {Spiecker}}, \bibinfo {author} {\bibfnamefont {A.~I.}\ \bibnamefont
  {Pavlov}}, \bibinfo {author} {\bibfnamefont {A.}~\bibnamefont {Shnirman}},\
  and\ \bibinfo {author} {\bibfnamefont {I.~M.}\ \bibnamefont {Pop}},\
  }\bibfield  {title} {\enquote {\bibinfo {title} {Solomon equations for qubit
  and two-level systems: Insights into non-{P}oissonian quantum jumps},}\
  }\href {https://doi.org/10.1103/PhysRevA.109.052218} {\bibfield  {journal}
  {\bibinfo  {journal} {Phys. Rev. A}\ }\textbf {\bibinfo {volume} {109}},\
  \bibinfo {pages} {052218} (\bibinfo {year} {2024})}\BibitemShut {NoStop}%
\bibitem [{\citenamefont {Kim}\ \emph {et~al.}(2023)\citenamefont {Kim},
  \citenamefont {Eddins}, \citenamefont {Anand}, \citenamefont {Wei},
  \citenamefont {van~den Berg}, \citenamefont {Rosenblatt}, \citenamefont
  {Nayfeh}, \citenamefont {Wu}, \citenamefont {Zaletel}, \citenamefont
  {Temme},\ and\ \citenamefont {Kandala}}]{kim23utility}%
  \BibitemOpen
  \bibfield  {author} {\bibinfo {author} {\bibfnamefont {Y.}~\bibnamefont
  {Kim}}, \bibinfo {author} {\bibfnamefont {A.}~\bibnamefont {Eddins}},
  \bibinfo {author} {\bibfnamefont {S.}~\bibnamefont {Anand}}, \bibinfo
  {author} {\bibfnamefont {K.~X.}\ \bibnamefont {Wei}}, \bibinfo {author}
  {\bibfnamefont {E.}~\bibnamefont {van~den Berg}}, \bibinfo {author}
  {\bibfnamefont {S.}~\bibnamefont {Rosenblatt}}, \bibinfo {author}
  {\bibfnamefont {H.}~\bibnamefont {Nayfeh}}, \bibinfo {author} {\bibfnamefont
  {Y.}~\bibnamefont {Wu}}, \bibinfo {author} {\bibfnamefont {M.}~\bibnamefont
  {Zaletel}}, \bibinfo {author} {\bibfnamefont {K.}~\bibnamefont {Temme}},\
  and\ \bibinfo {author} {\bibfnamefont {A.}~\bibnamefont {Kandala}},\
  }\bibfield  {title} {\enquote {\bibinfo {title} {Evidence for the utility of
  quantum computing before fault tolerance},}\ }\href
  {https://doi.org/10.1038/s41586-023-06096-3} {\bibfield  {journal} {\bibinfo
  {journal} {Nature}\ }\textbf {\bibinfo {volume} {618}},\ \bibinfo {pages}
  {500--505} (\bibinfo {year} {2023})}\BibitemShut {NoStop}%
\bibitem [{\citenamefont {{Google Quantum AI}}(2023)}]{google23qec}%
  \BibitemOpen
  \bibfield  {author} {\bibinfo {author} {\bibnamefont {{Google Quantum AI}}},\
  }\bibfield  {title} {\enquote {\bibinfo {title} {Suppressing quantum errors
  by scaling a surface code logical qubit},}\ }\href
  {https://doi.org/10.1038/s41586-022-05434-1} {\bibfield  {journal} {\bibinfo
  {journal} {Nature}\ }\textbf {\bibinfo {volume} {614}},\ \bibinfo {pages}
  {676--681} (\bibinfo {year} {2023})}\BibitemShut {NoStop}%
\bibitem [{\citenamefont {{Google Quantum AI and
  Collaborators}}(2025)}]{google25willow}%
  \BibitemOpen
  \bibfield  {author} {\bibinfo {author} {\bibnamefont {{Google Quantum AI and
  Collaborators}}},\ }\bibfield  {title} {\enquote {\bibinfo {title} {Quantum
  error correction below the surface code threshold},}\ }\href
  {https://doi.org/10.1038/s41586-024-08449-y} {\bibfield  {journal} {\bibinfo
  {journal} {Nature}\ }\textbf {\bibinfo {volume} {638}},\ \bibinfo {pages}
  {920--926} (\bibinfo {year} {2025})}\BibitemShut {NoStop}%
\end{thebibliography}%

\end{document}